\documentclass[11pt]{amsart}

\usepackage{amssymb}
\usepackage{amsthm}
\usepackage{amsfonts}
\usepackage{amsmath}
\usepackage{mathrsfs}
\usepackage{pmboxdraw}
\usepackage{verbatim} 
\usepackage{graphicx}
\usepackage{color}
\usepackage{subcaption}
\usepackage[colorlinks=true, citecolor=blue, filecolor=black, linkcolor=black, urlcolor=black]{hyperref}
\usepackage{cite}
\usepackage[normalem]{ulem}
\usepackage{subcaption}
\usepackage{bbm}
\usepackage{graphicx}
\usepackage{bm}
\usepackage{mathtools}
\mathtoolsset{showonlyrefs}
\usepackage{todonotes}
\usepackage{hyperref}

\newcommand{\RN}[1]{%
	\textup{\uppercase\expandafter{\romannumeral#1}}%
}

\def\wh{\widehat}
\def\wt{\widetilde}

\def\Re{ \mathrm{Re}}
\def\Im{ \mathrm{Im}}

\def\BB{\mathcal{B}}

\def\OO{\mathcal{O}}

\def\CC{\mathcal{C}}
\def\KK{\mathcal{K}}

\def\C{\mathbb{C}}

\def\P{\mathbf{P}}
\def\R{\mathbb{R}}

\def\q{\boldsymbol{q}}

\newcommand{\erfc}{\operatorname{erfc}}

\newcommand{\Ai}{\operatorname{Ai}}

\newcommand{\re}{\operatorname{Re}}

\newcommand{\Ext}{\operatorname{Ext}}
\newcommand{\Int}{\operatorname{Int}}

\usepackage{tikz}
\usetikzlibrary{arrows}
\usetikzlibrary{decorations.pathmorphing}
\usetikzlibrary{decorations.markings}
\usetikzlibrary{patterns}
\usetikzlibrary{automata}
\usetikzlibrary{positioning}
\usepackage{tikz-cd}
\tikzset{->-/.style={decoration={
			markings,
			mark=at position #1 with {\arrow{latex}}},postaction={decorate}}}

\tikzset{-<-/.style={decoration={
			markings,
			mark=at position #1 with {\arrowreversed{latex}}},postaction={decorate}}}

\usetikzlibrary{shapes.misc}\tikzset{cross/.style={cross out, draw, 
		minimum size=2*(#1-\pgflinewidth), 
		inner sep=0pt, outer sep=0pt}}

\usepackage{pgfplots}

\definecolor{dullmagenta}{rgb}{0.4,0,0.4}   
\definecolor{darkblue}{rgb}{0,0,0.4}
\hypersetup{linkcolor=black,citecolor=blue,filecolor=dullmagenta,urlcolor=darkblue}

\theoremstyle{plain}
\newtheorem*{thm*}{Theorem}
\newtheorem{thm}{Theorem}[section]
\newtheorem{lem}[thm]{Lemma}

\newtheorem*{prop*}{Proposition}
\newtheorem*{lem*}{Lemma}

\theoremstyle{definition}
\newtheorem*{eg*}{Example}
\newtheorem*{egs*}{Examples}
\newtheorem*{def*}{Definition}
\newtheorem*{Q*}{Question}

\theoremstyle{remark}
\newtheorem*{rmk*}{Remark}
\newtheorem*{rmks*}{Remarks}

\numberwithin{equation}{section}

\begin{document}
\title[Asymptotics for the correlation kernel of normal matrix models with merging singularity]{Asymptotics for the correlation kernel of normal matrix models with merging singularity}

\author{Shuyang He}
\address{School of Mathematical Sciences,
Fudan University,
Shanghai 200433, China}
\email{syhe24@m.fudan.edu.cn}

\author{Meng Yang}
\address{School of Mathematics and Statistics, Central South University, HNP-LAMA, Changsha 410083, China}
\email{mengyangrmt@csu.edu.cn}

\author{Lun Zhang}
\address{School of Mathematical Sciences, Center for Applied Mathematics and Shanghai Key Laboratory for Contemporary Applied Mathematics, 
Fudan University,
Shanghai 200433, China}
\email{lunzhang@fudan.edu.cn}

\date{}


\begin{abstract}
We consider the Ginibre ensemble with one macroscopic external charge in the random normal matrix model, also known as the determinantal Coulomb gas ensembles. In the critical case, where merging singularity appears, we study the macroscopic behavior of the correlation kernel, as well as how the kernel changes with one point moving toward the merging point. The results show that the kernel has similar Szeg\H{o} type asymptotics established by Ameur and Cronvall \cite{Szego}. Besides, as the point approaches the merging point, the kernel exhibits rich asymptotic behaviors in certain regimes. The tools we use for the proofs include the generalized Christoffel-Darboux identity constructed in earlier studies \cite{CDI}, established asymptotic behaviors and recurrence relations of the associated planar orthogonal polynomials and their norms \cite{2015,fine}. 
\end{abstract}

\maketitle

\section{Introduction and main results}
We consider a configuration $\{z_j\}_{j=1}^n$ of $n$ points in $\C$ with joint probability distribution 
\begin{equation} \label{Gibbs}
 \mathrm{d} \P_{n,N}(z_1,z_2,...,z_n) =\frac{1}{Z_N} \prod_{j>k} |z_j-z_k|^2 \prod_{j=1}^n \mathrm{e}^{-N Q(z_j)}\, \mathrm{d}A(z_j), 
\end{equation}
where $N$ is an integer that increases with the number of points $n$, $Z_N$ is the normalization constant, also known as the partition function, $Q:\C \to \R$ is a suitable function satisfying certain growth condition, called the external potential, and $\mathrm{d} A(z)$ is the normalized area measure on $\C$ defined as
\begin{equation}\label{area measure}
  \mathrm{d}A(z):=\frac{\mathrm{d} \bar{z}\wedge \mathrm{d}z}{2\pi\mathrm{i}}=\frac{\mathrm{d}x\wedge\mathrm{d}y}{\pi},
  \quad  z=x+\mathrm{i}y.
\end{equation}
\eqref{Gibbs} corresponds to the eigenvalue system of the random normal matrix model, which can be interpreted as the two-dimensional Coulomb gas ensemble. When $n$ and $N$ tend to infinity, while the ratio $n/N$ is fixed, the limiting distribution of $\{z_j\}$ is supported on a compact set $S\subset\C$, termed the droplet. A well-known example is the Ginibre ensemble, in which we take $Q(z)=|z|^2$, and the points tend to be uniformly distributed on a closed disk when $n$ and $N$ grow to infinity \cite{1965}. Another example is the elliptic Ginibre ensemble, with the choice $Q(z)=|z|^2-\tau\Re(z^2)$, $0<\tau<1$, which yields elliptic droplets \cite{1985elliptic}. In addition to the limiting distribution, people are also interested in other statistical behaviors, such as how the points are correlated. $k$-point correlation function ($k\leq n$) helps answer the question, which is defined as
\begin{equation}\label{k point function}
R_{n,k}(z_1,...,z_k):=\frac{n!}{(n-k)!}\frac{1}{Z_N}
\int_{\mathbb{C}^{n-k}}\prod_{j>l} |z_j-z_l|^2 \prod_{j=1}^n \mathrm{e}^{-N Q(z_j)}\prod_{l=k+1}^{n}\mathrm{d}A(z_l).
\end{equation}
In particular, the scaled $1$-point function $\frac{1}{n}R_{n,1}$ gives the mean density of the point system.
Moreover, the structure of \eqref{Gibbs} implies that the random point configuration is a determinantal point process, which means that there exists a correlation kernel ${\bf K}_{n}={\bf K}_{n,N}: \C^2\rightarrow \C$, so that the $k$-point correlation function can be derived by
\begin{equation}
R_{n,k}(z_1,...,z_k)=\det\big[{\bf K}_{n}(z_i,z_j)\big]_{i,j=1}^{k},
\end{equation}
and the correlation kernel is exactly the weighted reproducing kernel of planar orthogonal polynomials, namely
\begin{equation}\label{kernel}
{\bf K}_{n}(z,\zeta)=\mathrm{e}^{-\frac{N}{2}(Q(z)+Q(\zeta))}\sum_{j=0}^{n-1}\frac{1}{h_j}p_j(z)\overline{p_j(\zeta)},
\end{equation}
where $p_j=p_{j,N}$ is the $j$-th monic planar orthogonal polynomial with respect to weighted Lebesgue measure $\mathrm{e}^{-NQ}\mathrm{d}A$, and $h_j$ is the norming constant so that
\begin{equation}
\int_{\C}p_j(z)\overline{p_k(z)}\mathrm{e}^{-NQ(z)}\mathrm{d}A(z)=h_j\delta_{j,k}, \qquad  \delta_{j,k}=\begin{cases}1,&j=k\\0,&j\neq k\end{cases}.
\end{equation}
Therefore, the information of limiting distribution and correlation behavior of the points is encoded in the correlation kernel, and this calls for research in the asymptotics of the kernel.

In random matrix theory, much progress has been made toward understanding the asymptotic behavior of correlation kernels, revealing universality across different models. In the unitary ensemble, the point process corresponds to the eigenvalues of a random Hermitian matrix and therefore is confined to the real axis. The joint density of the eigenvalues $\{x_k\}$ is proportional to
\begin{equation}
\prod_{i<j}(x_i-x_j)^2\prod_{k=1}^n\mathrm{e}^{-nQ(x_k)}\mathrm{d}x_k.
\end{equation}
With suitable choice of $Q$, the spectrum of the system is always a union of intervals. In the bulk of these intervals, the correlation kernel at microscopic scale converges to the Sine kernel \cite{MR1435193,MR1715324,MR1702716}, while at the edge, where the limiting density $\psi_Q$ vanishes as a square root, the limiting kernel is the Airy kernel \cite{MR2012268}, i.e., for any $x^*$ in the bulk of these intervals and any endpoint $b$, 
\begin{align}
&\lim_{n\rightarrow +\infty}{\bf{K}}_{n,n}\left(x^*+\frac{u}{\psi_Q(x^*)n},x^*+\frac{v}{\psi_Q(x^*)n}\right)=\frac{\sin(u-v)}{\pi(u-v)},\\
&\lim_{n\rightarrow +\infty}{\bf{K}}_{n,n}\left(b+\frac{u}{(cn)^{2/3}},b+\frac{v}{(cn)^{2/3}}\right)=\frac{\Ai(u)\Ai'(v)-\Ai(v)\Ai'(u)}{u-v},
\end{align}
where $c=c(\psi_Q)$ is a constant and $\Ai$ is the Airy function. The limiting kernels on the right-hand side of the above two equations are irrelevant to the choice of points and $Q$, which makes the conclusion universal for a wide class of matrix models. Besides, it was studied in \cite{MR2254445,MR1949138} that if the limiting density vanishes quadratically in a critical point inside the spectrum, the Painlev\'{e} II kernel which can be expressed in terms of the Hasting-McLeod solution of the Painlev\'{e} II equation will emerge at that point. Analogous universal results emerge for random normal matrix models, where eigenvalues are distributed over $\C$. Regarding the microscopic scale, it was shown in \cite{MR2542983,MR2817648} that for any $z^*\in \Int(S)$ and general external potential $Q$,
\begin{equation}
\frac{1}{n\Delta Q(z^*)}{\bf K}_{n,n}\left(z^*+\frac{u}{\sqrt{n\Delta Q (z^*)}},z^*+\frac{v}{\sqrt{n\Delta Q(z^*)}}\right)\sim G(u,v):=\mathrm{e}^{u\bar{v}-\frac{|u|^2}{2}-\frac{|v|^2}{2}},\quad n\rightarrow +\infty,
\end{equation}
where $G(u,v)$ is known as the Ginibre kernel \cite{1965}. Here  ``$\sim$" means the limit up to a unimodular cocycle. Besides, it was proved in \cite{MR4366416} that for $z^*\in \partial S$ and general external potential $Q$,
\begin{equation}
\frac{1}{n\Delta Q(z^*)}{\bf K}_{n,n}\left(z^*+\frac{\mathrm{e}^{\mathrm{i}\theta}u}{\sqrt{n\Delta Q (z^*)}},z^*+\frac{\mathrm{e}^{\mathrm{i}\theta}v}{\sqrt{n\Delta Q(z^*)}}\right)\sim G(u,v)\frac{1}{2}\erfc\Big(\frac{u+\bar{v}}{\sqrt{2}}\Big),\quad n\rightarrow +\infty,
\end{equation}
where $\mathrm{e}^{\mathrm{i}\theta}$ corresponds to the unit outward normal vector at $z^*$, and $\mathrm{erfc}$ is the complementary error function. The right-hand side of the above identity is called the erfc-type
kernel also known as the Faddeeva plasma kernel \cite{Faddeeva}. Note that above results concerning bulk and edge universality both require $Q$ to meet certain general conditions (cf. \cite[Eq. (1.11)]{MR4366416}). For example, $\partial S$ needs to be a smooth Jordan curve, and this means that if we add insertions to a model and make the droplet multiply connected, the general results may not be eligible. Subsequently in the work \cite{fine}, the limiting correlation kernel at merging singularity caused by a macroscopic external insertion in the Ginibre ensemble was investigated, which revealed an anisotropic scaling behavior at the merging point and extended the Painlev\'{e} II kernel to the 2D Painlev\'{e} II kernel.

At the macroscopic scale, in \cite{Szego}, the asymptotic formula for the classical Ginibre ensemble was reviewed and generalized to the ``Szeg{\H{o}} type asymptotics". To be specific,  for a large class of potentials,  such that the droplet $S$ is simply connected with a smooth boundary, with both $z,\zeta$ in a neighborhood of $U$, the component of $\wh{\C}\backslash S$ containing $\infty$, where $\widehat{\C}=\C \cup \{\infty\}$ is the extended complex plane, it holds that
\begin{equation}\label{Szego aympt}
\mathbf{K}_{n,n}(z,\zeta)=\sqrt{2\pi n}\cdot\Delta Q(z)^{1/4}\Delta Q(\zeta)^{1/4}S(z,\zeta)\cdot c_n(z,\zeta)\left(1+\OO\big(n^{-\beta}\big)\right),\quad 0<\beta<1/4,
\end{equation}
where the (exterior) Szeg{\H{o}} kernel defined as
\begin{equation}\label{Szego kernel}
S(z,\zeta):=\frac{1}{2\pi}\frac{\sqrt{f^{\prime}(z)}\overline{\sqrt{f^{\prime}(\zeta)}}}{f(z)\overline{f(\zeta)}-1},
\end{equation}
emerges, and
\begin{equation}\label{cn}
c_n(z,\zeta):=\left(f(z)\overline{f(\zeta)}\right)^n\mathrm{e}^{\mathrm{i}\frac{n}{2}\Im(\mathscr{Q}(z)-\mathscr{Q}(\zeta))}\mathrm{e}^{\mathrm{i}\frac{1}{2}\Im(\mathscr{H}(z)-\mathscr{H}(\zeta))}
\end{equation}
is a cocycle. Here, $f:U\rightarrow \wh\C\setminus \{|z|\leq 1\}$ is the unique conformal mapping normalized by $f(\infty)=\infty$ and $f^{\prime}(\infty)>0$, and we choose branch of the square root which is positive at infinity. To avoid a conflict of notation, we write $f$ for the mapping denoted by $\phi$ originally in \cite{Szego}. 
$\mathscr{Q}$ and $\mathscr{H}$ are unique holomorphic functions in a neighborhood of $\partial U$, so that 
\begin{equation}
\Re \mathscr{Q}(z)=Q(z), \qquad \Re \mathscr{H}(z)=\log\sqrt{\Delta Q(z)}, \qquad\forall z\in\partial U,
\end{equation}
with $\Im \mathscr{Q}(\infty)=\Im \mathscr{H}(\infty)=0 $. 
Recently in \cite{MR5125534}, the exterior Szeg{\H{o}} type asymptotics previously established in \cite{Szego} was extended to the case where the coincidence set contains both a connected droplet and an outpost (a smooth Jordan curve), characterized in terms of a generalized Szeg{\H{o}} kernel.
Beyond these general results, investigating some models with special external conditions that do not satisfy the general requirements can also facilitate the discovery of new phenomena. 
For example, in \cite{CDI}, the limiting density function of the induced Ginibre ensemble was derived, corresponding to the case where we fix a point charge $c$ on the boundary. The insertion of the point charge disrupts the radial symmetry feature of the original Ginibre ensemble. Additionally, also in \cite{CDI}, the lemniscate ensemble with $d$-fold symmetry was studied, where the droplet undergoes a phase transition from one to $d$ connected components. Such characteristic departs from the general requirements for droplets in universal results mentioned above.

The special model that interests us is
the Ginibre ensemble with a macroscopic external charge introduced in \cite{2015}, whose external potential has the form of
\begin{equation}\label{potential}
Q(z)=|z|^2+2c\log\frac{1}{|z-a|},\quad a,c>0.
\end{equation}
It has been shown in \cite{2015} that when the ratio $t$ between $n$ and $N$ increases from $0$ to infinity, the shape of the droplet transitions from being simply connected to doubly connected, and the critical condition is given by 
\begin{equation}\label{critical}
\frac{n}{N}=t\rightarrow t_c:=a(a+2\sqrt{c}), \qquad  n,N\rightarrow \infty .
\end{equation}
Specifically, we take
\begin{equation}\label{n and N}
\frac{n}{N}=t=t_c+\mathcal{O}\Big(\frac{1}{N^{2/3}}\Big),\qquad n,N\rightarrow \infty.
\end{equation} 
In the critical case, where the droplet can be expressed as
\begin{equation}\label{droplet}
  S=\overline{D\left(0,\sqrt{t_c+c}\right)} \backslash D\left(a,\sqrt{c}\right),\qquad D(z,r):=\{w:|w-z|<r\}, \qquad r>0,
\end{equation}
a merging point $b_c\in \partial D(0,\sqrt{t_c+c})\cap \partial D(a,\sqrt{c})$ emerges (a double point according to Sakai\cite{sakai}), satisfying
\begin{equation}\label{bc}
b_c=a+\sqrt{c}.
\end{equation}
Combining \eqref{critical}, \eqref{bc}, and \eqref{n and N}, one can check that
\begin{equation}\label{c+t and bc}
c+t=b_c^{2}+\frac{2b_cs}{\gamma_cN^{2/3}},
\end{equation}
where we define
\begin{equation}\label{s,gamma_c}
\gamma_c:=\frac{2b_c^{1/3}c^{1/6}}{a^{1/3}},\qquad s:=\frac{\gamma_cN^{2/3}}{2b_c}(t-t_c).
\end{equation}

The strong asymptotics of orthogonal polynomials and norming constant $h_n$ in this model, preserving only the leading terms, were first obtained in \cite{2015} by Riemann-Hilbert problems (RHPs).
 Subsequently in \cite{CDI}, a generalized Christoffel-Darboux identity (CDI) was constructed, which allows the derivative of the kernel function to be expressed in terms of only three orthogonal polynomials $p_{n-1}$, $p_n$ and $p_{n+1}$. Unlike in the 1D case where people can express the correlation kernel in terms of only $p_{n-1}$ and $p_n$ using CDI, except for some solvable cases (e.g. the Ginibre ensemble), planar orthogonal polynomials do not have analogous recurrence relations \cite{AKEMANN2002100,MR1982915}. Therefore, we often need to construct different types of generalized CDI to simplify the expression for the kernel in different models. Following this, the work in \cite{fine} made several advances on the model: it used partial Schlesinger transform to derive fine asymptotics for the polynomials and the norming constant, explicitly preserving sub-leading terms, and also established recurrence relations to express $p_{n\pm 1}$ in terms of $p_n$. By utilizing the generalized CDI, fine asymptotics, and the recurrence relations, \cite{fine} provided a detailed study of the rich microscopic behaviors of the kernel at the merging point $b_c$. Later in \cite{partition}, the asymptotics for the associated partition function $Z_n$ were derived. 
 
 In this paper, we aim to investigate the macroscopic behavior of the correlation kernel ${\bf{K}}_n(z,\zeta)$, and examine the variation of the kernel as one point $z$ approaches the merging point $b_c$. Our results are stated in the next section.
 
\subsection{Main results}
To present our results, we first review some facts from \cite{2015,fine}.

\begin{figure}[htbp]
    \centering
    \includegraphics[width=0.5\textwidth]{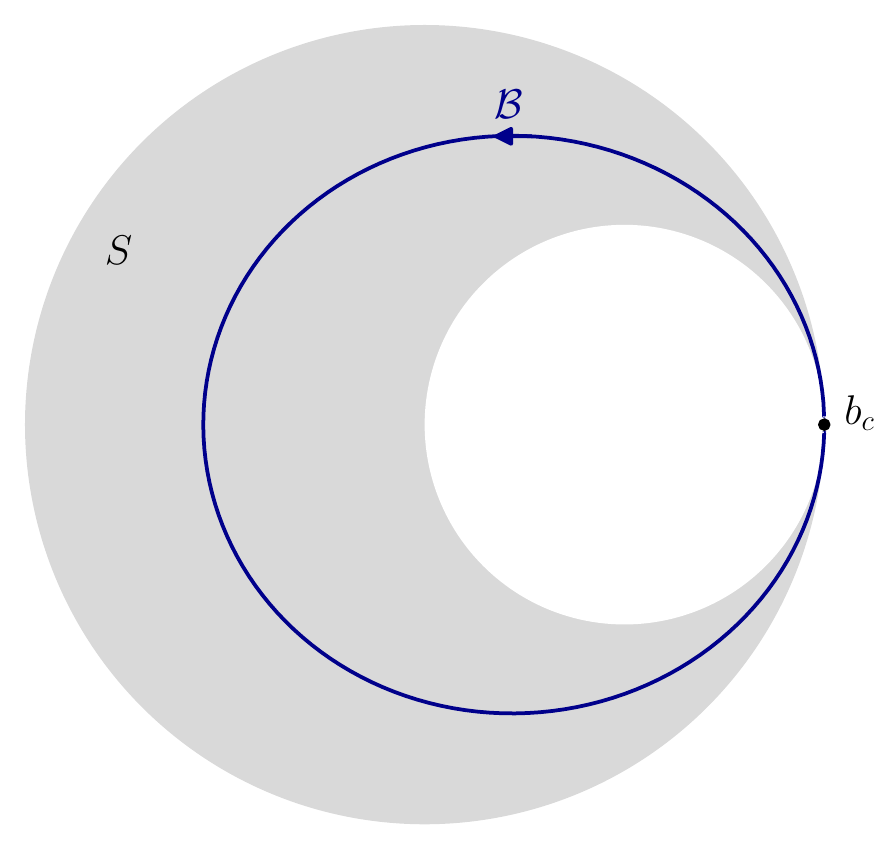}
    \caption{Plot of the droplet $S$ (the gray shaded area), the merging point $b_c$ (the black dot), and the Szeg{\H{o}} curve $\BB$ (the blue line) when we take $a=c=1$}
    \label{fig:mathcal_B}  
\end{figure}

The $\phi$-function is defined by 
\begin{equation}\label{phi}
\phi(z):=az-(c+t)\log z+c\log(z-a)+t\ell,
\end{equation}
where $\ell$ is the Robin constant given by
\begin{equation}\label{l}
\ell:=\frac{1}{t}\big((c+t)\log \beta -c\log (\beta -a)-a\beta\big).
\end{equation}
Here, $\beta$ is a critical point of $\phi$ and let $b$ denote another. To be specific,
\begin{equation}\label{b and beta}
\beta:=\frac{a^2+t-\sqrt{(t-a^2)^2-4a^2c}}{2a},
\qquad b:=\frac{a^2+t+\sqrt{(t-a^2)^2-4a^2c}}{2a}.
\end{equation}
The $g$-function is given by
\begin{equation}\label{g}
  g(z):=\begin{cases}\log z+\frac{c}{t}\log\left(\frac{z}{z-a}\right),& z\in \Ext(\BB),\\
\frac{az}{t}+\ell,& z\in \Int(\BB),
\end{cases}
\end{equation}
where we take the principal branch of the square root.
The Szeg{\H{o}} curve $\BB$ (shown in Figure \ref{fig:mathcal_B}) is a simple closed curve oriented counterclockwise enclosing $0$ and $a$, satisfying
\begin{equation}\label{Szego curve}
\re \phi(z)=0,\qquad z\in \BB.
\end{equation}
One can check that $b_c\in \BB$.

\begin{figure}[htbp]
    \centering
    \includegraphics[width=0.6\textwidth]{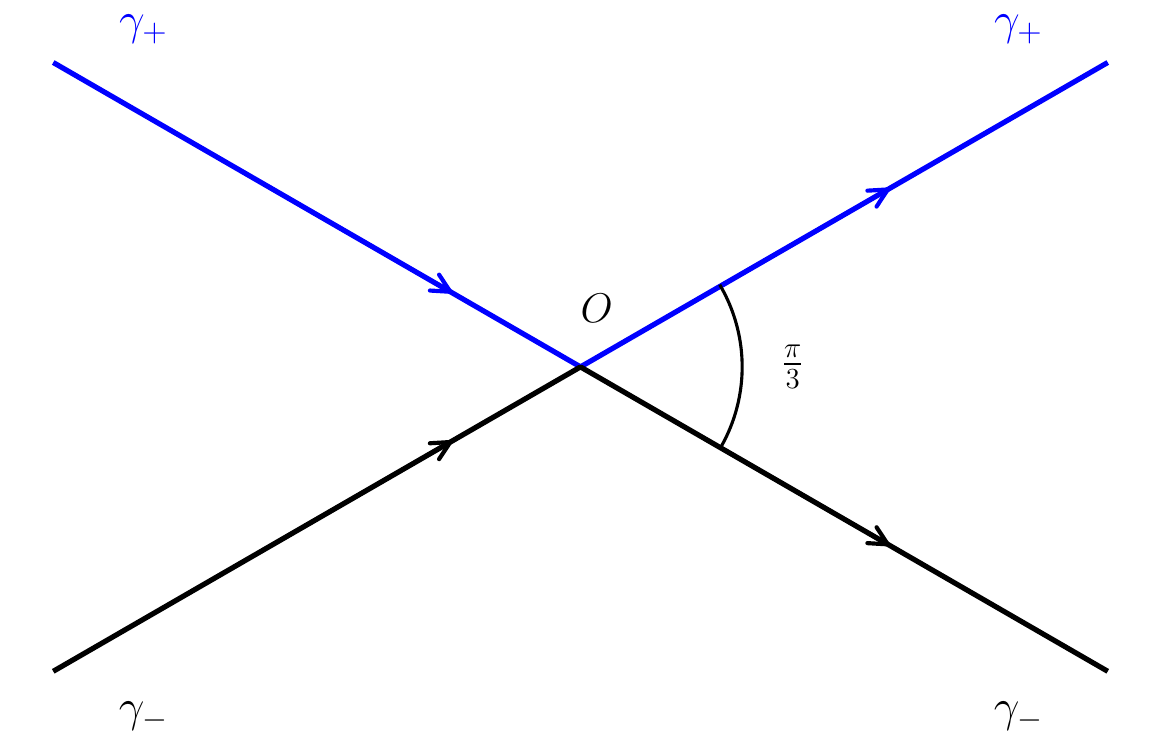}
    \caption{Plot of $\gamma_+$ (the blue line) and $\gamma_-$ (the black line)}
    \label{fig:gamma}  
\end{figure}

To describe the local behavior of the orthogonal polynomials near the merging point $b_c$, a local RHP is set in \cite[Sect. 6.2]{2015} which is related to the Hastings-McLeod solution of the Painlev\'{e} II equation 
\begin{equation}\label{eq:PII}
    q''(s)=sq(s)+2q^3(s)
\end{equation}
characterized by 
\begin{equation}\label{eq:qboundary}
    q(s)\sim \Ai(s), \qquad s\to +\infty.
\end{equation}
More precisely, this RHP reads as follows \cite{MR2254445,2015}. $\wt{\Psi}:\C\rightarrow\C^{2\times 2}$ \cite{MR2254445,2015} is a matrix-valued function satisfying the following conditions,  
\begin{equation} \label{PII RHP}
  \begin{cases}
\wt{\Psi}_+(\xi;s)=\wt{\Psi}_-(\xi;s)\begin{pmatrix}1&0\\1&1
\end{pmatrix},& \xi\in \gamma_+,\\
\wt{\Psi}_+(\xi;s)=\wt{\Psi}_-(\xi;s)\begin{pmatrix}1&-1\\0&1
\end{pmatrix},& \xi\in \gamma_-,\\
\wt{\Psi}(\xi;s)=\Bigg(I+\frac{1}{2\mathrm{i}\xi}\begin{pmatrix}r(s)&q(s)\\-q(s)&-r(s)\end{pmatrix}+\OO\left(\xi^{-2}\right)\Bigg)\mathrm{e}^{-\mathrm{i}(\frac{4}{3}\xi^3+s\xi)\sigma_3},&|\xi|\rightarrow +\infty,\\
\wt{\Psi}(\xi;s) \ \text{is holomorphic}, & \text{otherwise}.
\end{cases}
\end{equation}
Here, $r(s):=q^\prime (s)^2-sq(s)^2-q(s)^4$, $I$ is the identity matrix, $\sigma_3=\begin{pmatrix}1&0\\0&-1\end{pmatrix}$ is the third Pauli matrix and $\gamma_{\pm}: \R\rightarrow \C$ are two piecewise straight contours (shown in Figure \ref{fig:gamma}) defined as
\begin{equation}\label{gamma pm}
  \gamma_+(t)=\begin{cases}t\mathrm{e}^{-\mathrm{i}\frac{\pi}{6}},& -\infty<t\leq 0,\\ t\mathrm{e}^{\mathrm{i}\frac{\pi}{6}},& 0<t< +\infty,\end{cases} \qquad 
   \gamma_-(t)=\begin{cases}t\mathrm{e}^{\mathrm{i}\frac{\pi}{6}},& -\infty<t\leq 0,\\ t\mathrm{e}^{-\mathrm{i}\frac{\pi}{6}},& 0<t< +\infty.\end{cases}
\end{equation}
The curve is oriented in the direction of increasing $t$. $\wt{\Psi}_+$ and $\wt{\Psi}_-$ are the boundary values as a point tends to $\xi\in \gamma_\pm$ from the left and right sides of the oriented curves, respectively. The same convention applies to analogous boundary values in the RHPs throughout.
For later use, we set  $\Psi:\C\rightarrow\C^{2\times 2}$ to be the analytic continuation of $\wt{\Psi}$ from the upper sector, defined by
\begin{equation}\label{Psi}
  \Psi(\xi;s):=\begin{cases}
  \wt{\Psi}(\xi;s), &\frac{\pi}{6}<\arg \xi <\frac{5\pi}{6},\\
  \wt{\Psi}(\xi;s)\begin{pmatrix}0&-1\\1&1\end{pmatrix},&\frac{7\pi}{6}<\arg \xi<\frac{11\pi}{6},\\
   \wt{\Psi}(\xi;s)\begin{pmatrix}1&0\\1&1\end{pmatrix},& \text{otherwise}.
  \end{cases}
\end{equation} 

Let $D_c$ be a fixed neighborhood of the merging point $b_c$. A univalent map $\xi: D_c\rightarrow \C$ is chosen in \cite{2015} so that
\begin{equation}\label{xi}
\xi(\beta)=-\xi(b), \qquad -2\mathrm{i}\Big(\frac{4}{3}\xi(z)^3+\hat{s}\xi(z)+\frac{8}{3}\xi(\beta)^3\Big)=N\phi(z),\qquad z\in D_c,
\end{equation}
where
\begin{equation}\label{s hat}
\hat{s}:=-4\xi(\beta)^2=s\big(1+\OO (t-t_c)\big).
\end{equation}
Let $b_c^*$ be the preimage of $0$ under $\xi$, and by \eqref{xi} we have
\begin{equation}\label{b_c^*}
  b_c^*:=\xi^{-1}(0)=b_c+\frac{s}{2\gamma_cN^{2/3}}+\mathcal{O}\big(N^{-4/3}\big).
\end{equation}

Throughout the three main theorems below, we consider the model with the external potential \eqref{potential} in the critical case where $\frac{n}{N}=t=t_c+\OO(N^{-2/3})$, and $t_c$ is defined as in \eqref{critical}. Specifically, We analyze the asymptotics of the kernel as $z$ approaches the merging point $b_c$, while $\zeta$ remains bounded away from $b_c$.

\begin{thm}[Correlation kernel asymptotics away from $b_c$]\label{Thm_case 12}
When both $z,\zeta \notin D_c$, the correlation kernel has the following asymptotics.\\
If $z,\zeta\in \Ext(\mathcal{B})$,
\begin{equation}\label{thm1.1first}
\begin{split}
{\bf K}_{n}(z,{\zeta})
&=\sqrt{\frac{N(c+t)}{2\pi}}\frac{1}{z\overline{\zeta}-c-t}\frac{|z-a|^{Nc}|\zeta-a|^{Nc}}{(z-a)^{Nc}(\overline\zeta-a)^{Nc}}(z\overline{\zeta})^{(c+t)N}\Big(\frac{1}{c+t}\Big)^{N(c+t)}\\
&\qquad \times 
\mathrm{e}^{N(c+t)-\frac{N}{2}|z|^2-\frac{N}{2}|\zeta|^2}\Big(1+\mathcal{O}\big(N^{-1/3}\big)\Big),
\end{split}
\end{equation}
where the error bound is uniform over a compact subset of $\Ext(\BB)\setminus D_c$.\\
If $z,\zeta\in \Int(\mathcal{B})$,
    \begin{equation}\label{thm1.1second}
    \begin{split}
{\bf K}_{n}(z,{\zeta})&=\sqrt{\frac{Nc}{2\pi}}
  \frac{|z-a|^{Nc}|\zeta-a|^{Nc}}{c-(z-a)(\bar{\zeta}-a)}\Big(\frac{1}{c+t}\Big)^{N(c+t)}\mathrm{e}^{N(c+t)-\frac{N}{2}|z|^2-\frac{N}{2}|\zeta|^2} \\
&\qquad\times\mathrm{e}^{Naz}\mathrm{e}^{\mathrm{i}\frac{16}{3}\xi(\beta)^3}\mathrm{e}^{tN\ell}\Big(\mathrm{e}^{Na\zeta}\mathrm{e}^{\mathrm{i}\frac{16}{3}\xi(\beta)^3}\mathrm{e}^{tN\ell}\Big)^*\Big(1+\mathcal{O}\big(N^{-1/3}\big)\Big),
\end{split}
    \end{equation}
where $\xi$ is defined in \eqref{xi} and
the error bound is uniform over a compact subset of $\Int(\BB)\setminus D_c$.
\end{thm}
Note that if we remove the insertion by taking $c=0$, and then set $t=1$, the exterior result \eqref{thm1.1first} reduces to the classical Ginibre case \cite{1965}. However, the interior result \eqref{thm1.1second} is no longer eligible for $c=0$. This is because for classical Ginibre ensemble, we do not have the interior edge, and by \cite[Theorem 2.2]{Szego}, at this time, for $z,\zeta\in\Int \BB$ and $z\neq \zeta$, $\mathbf{K}_n(z,\zeta)$ is exponentially small with $n,N$ growing.
Moreover, one can check that our result \eqref{thm1.1first} in Theorem \ref{Thm_case 12}, matches the general framework in \eqref{Szego aympt} (from \cite[Thm. 1.3]{Szego}), by taking $t=1$ and choosing
\begin{equation}
f(z)=\frac{z}{\sqrt{c+t}},\qquad 
\mathscr{Q}(z)=c+t-c\log(c+t)-2c\log\left(1-\frac{a}{z}\right), \quad \mathscr{H}(z)=0
\end{equation}
in \eqref{Szego kernel} and \eqref{cn}.
This indicates that our exterior result is also a ``Szeg{\H{o}} type asymptotic" formula, with Szeg{\H{o}} kernel defined in \eqref{Szego kernel} having the form of
\begin{equation}
S(z,\zeta)=\frac{\sqrt{c+t}}{2\pi}\frac{1}{z\bar{\zeta}-c-t}.
\end{equation}
This Szeg{\H{o}} kernel also appears in the following two theorems.
Another remark is that if we let both $z,\zeta$ be two points on the exterior edge (or both on the interior edge), such that $|z-\zeta|>\delta$ for some fixed $\delta>0$, it is easy to check that $|{\bf K}_{n}(z,{\zeta})|=\OO(\sqrt{N})$ in Theorem \ref{Thm_case 12}. When one point lies on the exterior edge and the other on the interior edge, it is also direct to check that the ($\sqrt{N}$) scaling remains unchanged. The difference between exterior and interior asymptotics, however, lies in the asymptotics of the orthogonal polynomials shown in Theorem \ref{Thm_fine asymptotics} below. While Theorem \ref{Thm_case 12}, in agreement with general results as illustrated above, focuses on the macroscopic behavior of the kernel, the next two main theorems provide insight into the case where $z$ moves closer to the merging point $b_c$. These results are not covered by general results, as one of our points $\zeta$ is in macroscopic scaling while the other point $z$ is in microscopic scaling. For convenience, we introduce a shrinking disk $D_{\tau} := \{ z : |z - b_c^*| \leq \frac{1}{N^{\tau}} \}$. 
\begin{thm}[Correlation kernel asymptotics in $D_c\backslash D_{\tau}$]\label{Thm_case 3}
 When $\zeta \in \Ext(\BB)\backslash D_c$ and $z\in \Ext(\BB)\cap(D_c\backslash D_{\tau})$ with $0<\tau<1/3$, the correlation kernel has the following asymptotics:
\begin{equation}\begin{split}
{\bf K}_{n}(z,{\zeta})
=&\ \sqrt{\frac{N(c+t)}{2\pi}}\frac{1}{z\overline{\zeta}-c-t}\frac{|z-a|^{Nc}|\zeta-a|^{Nc}}{(z-a)^{Nc}(\overline\zeta-a)^{Nc}}\\
&\times (z\overline{\zeta})^{N(c+t)}\Big(\frac{1}{c+t}\Big)^{N(c+t)}
\mathrm{e}^{N(c+t)-\frac{N}{2}|z|^2-\frac{N}{2}|\zeta|^2}\\
&\times \Bigg[\left(1+\OO\Big(\frac{N^{\tau}}{N^{1/3}}\Big)\right)-\mathrm{e}^{\mathrm{i} \frac{16}{3} \xi(\beta)^3} \mathrm{e}^{N \phi(z)}\frac{q({s})\gamma_c}{2(z-b_c^*)N^{1/3}}\left(1+\OO\Big(\frac{1}{N^{\tau}},\frac{N^{\tau}}{N^{1/3}}\Big)\right) \Bigg].
\end{split}
\end{equation}
Here, $\xi$, $\phi$ are defined in \eqref{xi}, \eqref{phi}, respectively, $q$ solves the Painlev\'{e} II equation \eqref{eq:PII} with the boundary condition \eqref{eq:qboundary},  and $\OO\left(\frac{1}{N^{\tau}},\frac{N^{\tau}}{N^{1/3}}\right)$ means $\OO\left(\max\left\{\frac{1}{N^{\tau}},\frac{N^{\tau}}{N^{1/3}}\right\}\right)$. All error bounds are uniform for $\zeta$ in a compact subset of $\Ext(\BB)\setminus D_c$ and $z \in \Ext(\BB)\cap \left(D_c\setminus D_{\tau}\right)$.
\end{thm} 

\begin{figure}[htbp]
    \centering
    \includegraphics[width=0.8\textwidth]{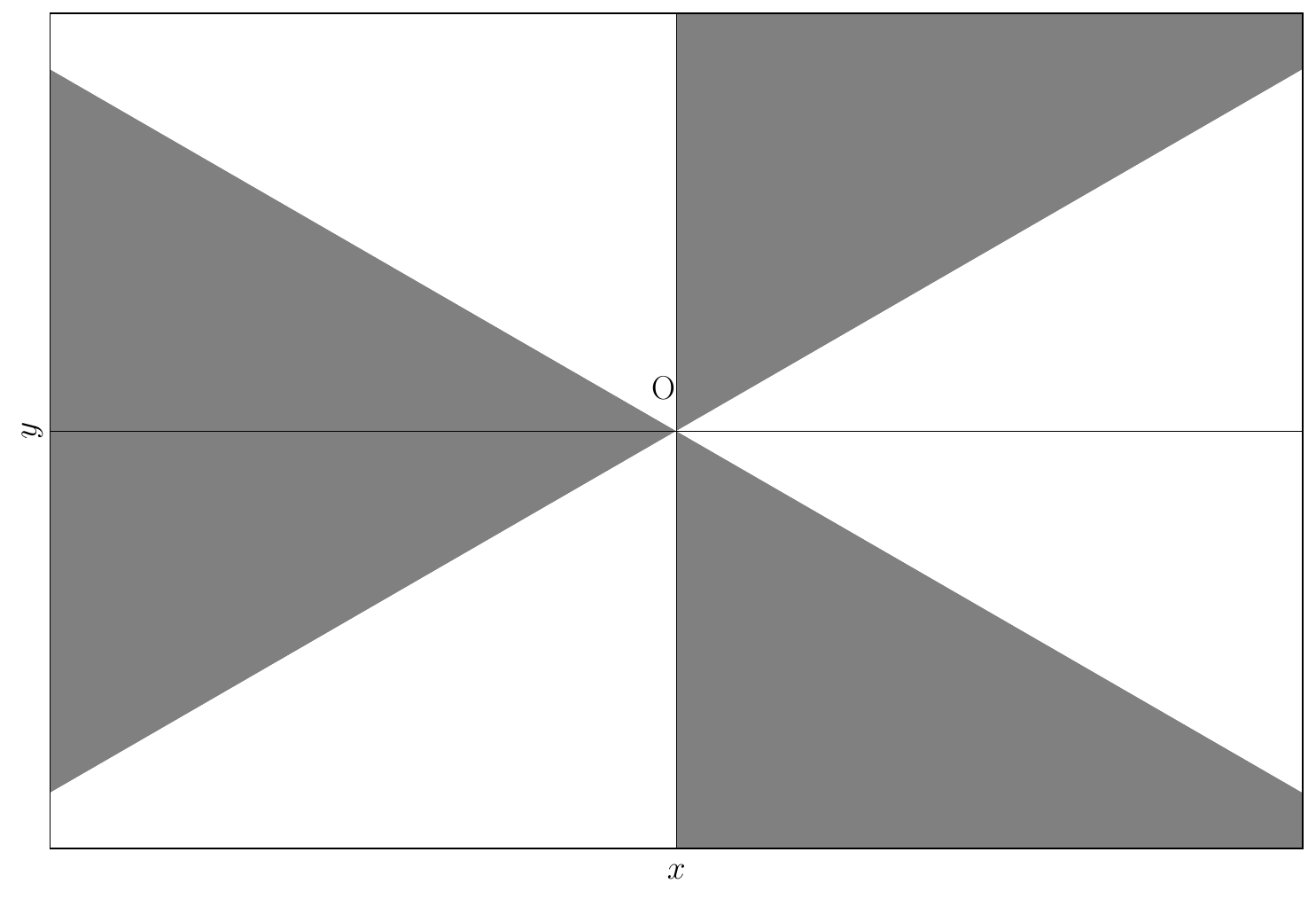}
    \caption{Plot of $D_1$ (the gray region) and $D_2$ (the white region) on the $(x,y)$-plane where $u=N^{-\tau}(x+\mathrm{i}y)$}
    \label{fig:D}  
\end{figure}

The condition $z\in D_c\setminus D_{\tau}$ indicates that $\frac1{z-b_c^*}=\OO(N^{\tau})$. In the last error term, for $0<\tau<1/6$, $\OO(N^{-\tau})$ is the main error, while $\OO(N^{\tau-1/3})$ becomes dominant as $1/6<\tau<1/3$. One can see later that the asymptotics of our orthogonal polynomials involve two terms with distinct prefactors in Theorem \ref{Thm_fine asymptotics}, and thus our asymptotics for the kernel also consist of the addition of two terms correspondingly (as shown inside the square bracket). If we only retain the first term within the square bracket, the formula becomes structurally the same as the exterior result in Theorem \ref{Thm_case 12}. When $z$ moves away from $b_c$ along the external boundary of the droplet, $\Re (\phi)<0$, so that the second term in the square bracket is exponentially smaller than the first term. In this case, the second term becomes negligible and thus Theorem \ref{Thm_case 3} matches Theorem \ref{Thm_case 12} by setting $\tau=0$. However, when $z\in D_c\backslash D_{\tau}$, the asymptotics of the kernel differ depending on the regimes. Let $z=b_c+u$ and by \eqref{b_c^*} we have $u^{-1}=\OO(N^{\tau})$. Using \eqref{c+t and bc} and \eqref{phi}, we have (see \cite[Eq. (5.6)]{fine})
\begin{equation}\label{nobody 1003}
\mathrm{e}^{N\phi(z)}\mathrm{e}^{\mathrm{i}\frac{16}{3}\xi(\beta)^3}=\mathrm{e}^{Nau}\Big(1+\frac{u}{\sqrt{c}}\Big)^{Nc}\Big(\frac{b_c}{b_c+u}\Big)^{Nb_c^2+N^{1/3}\frac{2b_cs}{\gamma_c}}\left(1+\OO\Big(\frac{1}{N^{1/3}}\Big)\right).
\end{equation}
For simplicity, we discuss the cases where $\tau>1/6$ and one can expand the above identity to get
\begin{equation}\begin{split}\label{expansion for e^Nphi}
\mathrm{e}^{N\phi(z)}\mathrm{e}^{\mathrm{i}\frac{16}{3}\xi(\beta)^3}=\exp\left(N\left(\frac{u^3}{3}\Big(\frac{1}{\sqrt{c}}-\frac{1}{b_c}\Big)-\frac{u^4}{4}\Big(\frac{1}{c}-\frac{1}{b_c^2}\Big)+\frac{u^5}{5}\Big(\frac{1}{c^{3/2}}-\frac{1}{b_c^3}\Big)\right)-\frac{2suN^{1/3}}{\gamma_c}\right)\\
\times\left(1+\OO\big(N^{1/3}u^2\big)\right),
\end{split}
\end{equation}
where $\frac{1}{\sqrt{c}}-\frac{1}{b_c}>0$ according to \eqref{bc}. When $u=N^{-\tau}(x+\mathrm{i}y)$ $(x,y\in\R, \frac1{\max\{|x|,|y|\}}=\OO(1))$ lies in a compact subset of $D_1:=\{(x,y)| x^3-3xy^2<0\}$, $\Re (u^3)<0$ uniformly and thus $\exp(N\phi(z))$ is exponentially small. In this circumstance, the second term in the square bracket of the asymptotics of the kernel is negligible.
Conversely, with $u=N^{-\tau}(x+\mathrm{i}y)$ in a compact subset of $D_2:=\{(x,y)| x^3-3xy^2>0\}$, $\exp({N\phi(z)})$ is exponentially large and the second term within the square bracket dominates the asymptotics. $D_1$ and $D_2$ are shown in Figure \ref{fig:D}.
Notably, although the asymptotics has distinct forms across different regions, the kernel always satisfies a square-root bound as $n$ grows, namely $|{\bf K}_n(z,\zeta)|=\OO(\sqrt{N})$. The rigorous proof can be found in the \hyperref[appendix]{Appendix}. This result contrasts with people's expectation that a stronger correlation would emerge as $z$ approaches the singularity. 

\begin{figure}[htbp]
    \centering
    \begin{subfigure}[b]{0.9\textwidth}
        \centering
        \includegraphics[width=\textwidth]{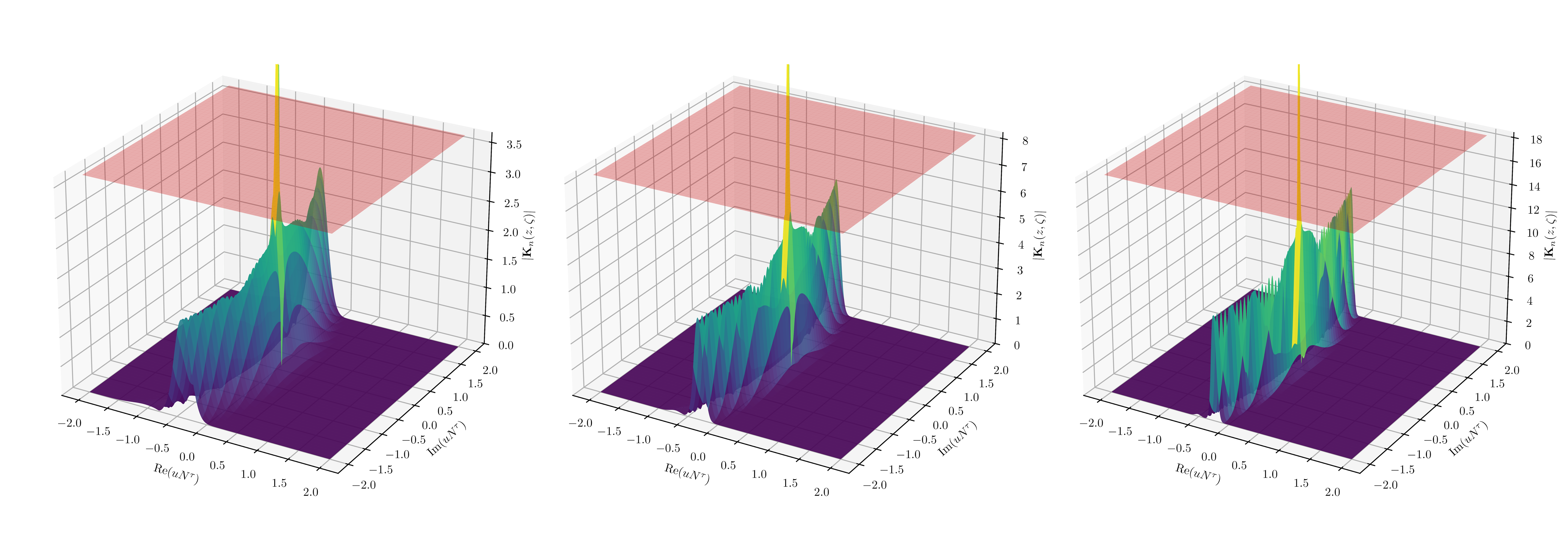}
        \caption{$\tau=\frac{1}{6}$, from left to right $N=200$, $1000$, $5000$}
        \label{fig:sub1}
    \end{subfigure}
 
    \begin{subfigure}[b]{0.9\textwidth}
        \centering
        \includegraphics[width=\textwidth]{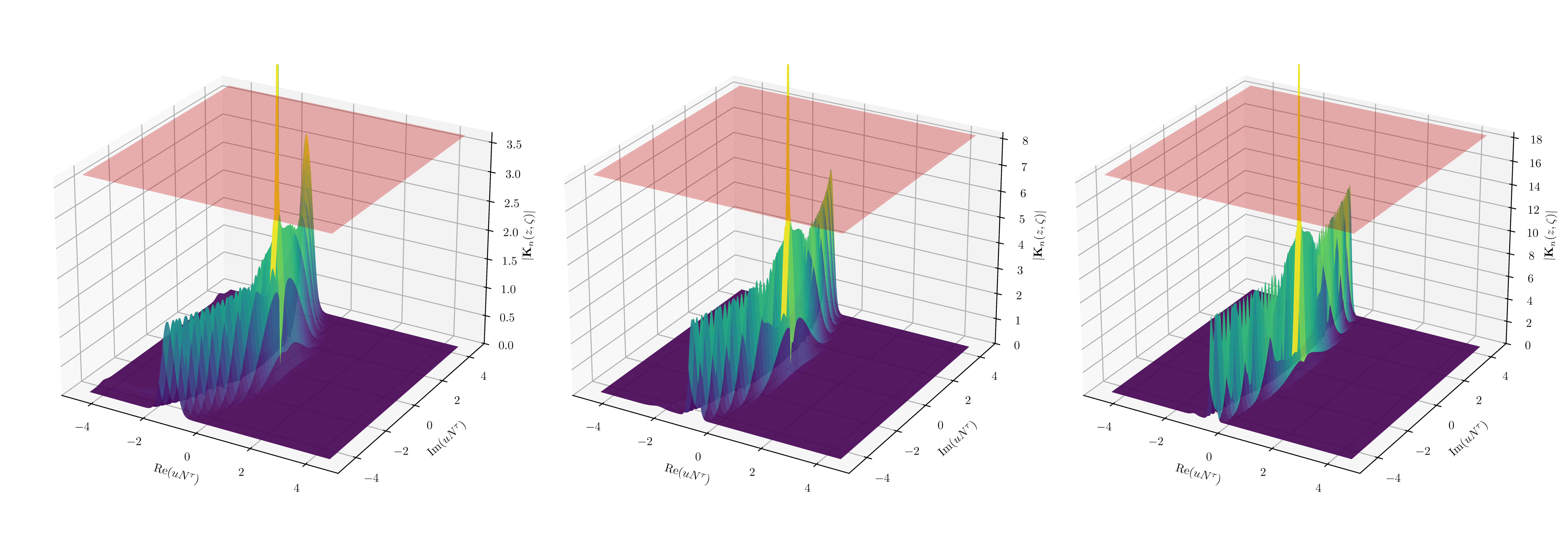}
        \caption{$\tau=\frac{1}{4}$, from left to right $N=200$, $1000$, $5000$}
        \label{fig:sub2}
    \end{subfigure}

    \begin{subfigure}[b]{0.9\textwidth}
        \centering
        \includegraphics[width=\textwidth]{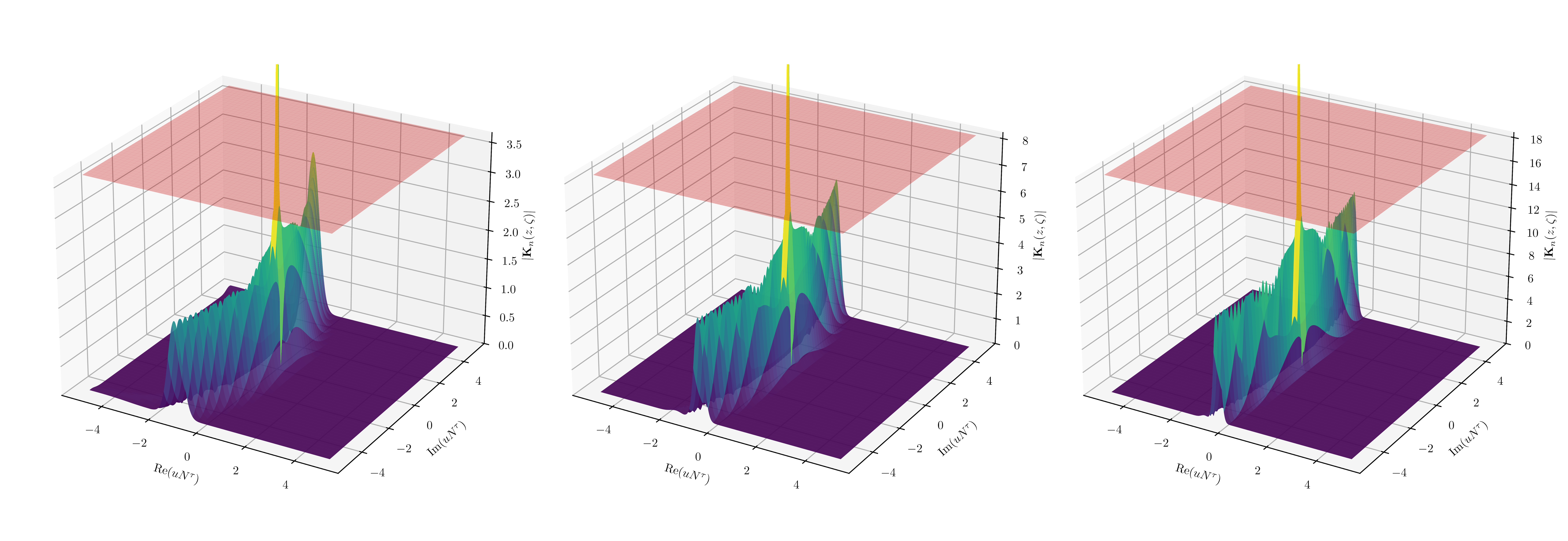}
        \caption{$\tau=\frac{3}{10}$, from left to right $N=200$, $1000$, $5000$}
        \label{fig:sub3}
    \end{subfigure}
    \caption{Comparison of the kernel asymptotics evaluated on the complex $uN^{\tau}$-plane when we take $a=c=s=1$ and $\zeta=\mathrm{i}\cdot\sqrt{c+t}$, $|{\bf K}_n(z,\zeta)|$ of $z=b_c+{u}$ (the green-blue surface) and $|{\bf K}_n(z,\zeta)|$ of $z=\sqrt{c+t}\cdot\mathrm{e}^{\mathrm{i}\pi/4}$ (the red horizontal plane)}
    \label{fig:kernel_asympts}
\end{figure}

In Figure \ref{fig:kernel_asympts}, we illustrate $|{\bf K}_n(z,\zeta)|$ numerically. The red plane shows $|{\bf K}_n(z,\zeta)|$ for $z,\zeta$ away from $b_c$ (the result in \ref{Thm_case 12}), while the green-blue surface shows $|{\bf K}_n(z,\zeta)|$ for $\zeta$ away from $b_c$ but $z-b_c=u\geq N^{-\tau}$ on the complex $uN^{\tau}$-plane (the result in Theorem \ref{Thm_case 3}). One can see that in fact, in both cases, the kernel shows the same square-root increase rate in terms of $N$. The explosive growth observed in the graphs near the origin is due to the singularity at $b_c^*$. Since $z$ is outside the shrinking disk ($\frac 1{uN^{\tau}}=\OO(1)$), we only need to focus on the behavior away from this central singularity.
Here, we did not discuss the interior case when $z,\zeta\in \Int (\BB)$, but we believe that the result should be similar.

In the following theorem, we discuss the case where $z$ goes inside the shrinking disk.
\begin{thm}[Correlation kernel asymptotics in $D_c$]\label{Thm_case 4} 
When $\zeta \in \Ext(\BB)\backslash D_c$, $z\in \Ext(\BB)\cap D_c$, $z=b_c+\OO(N^{-1/3})$, the correlation kernel has the following asymptotics
\begin{equation}\begin{split}
  {\bf K}_{n}(z,{\zeta})=&\ \sqrt{\frac{N(c+t)}{2\pi}}\frac{1}{z\bar{\zeta}-c-t}\frac{|z-a|^{Nc}|\zeta-a|^{Nc}}{(z-a)^{Nc}(\overline\zeta-a)^{Nc}}(z\bar{\zeta})^{N(c+t)}
  \Big(\frac{1}{c+t}\Big)^{N(c+t)}\\
&\times  \mathrm{e}^{N(c+t)-\frac{N}{2}|z|^2-\frac{N}{2}|\zeta|^2}
  \mathrm{e}^{\mathrm{i}\frac{8}{3}\xi(\beta)^3}\mathrm{e}^{\frac{N}{2}\phi(z)} \Psi_{21}\big(\xi(z);s\big)
\left(1+\OO\big(N^{-1/3}\big)\right),
\end{split}\end{equation}
where  $\xi$, $\phi$ are defined in \eqref{xi}, \eqref{phi}, respectively, $\Psi_{21}$ stands for the $(2,1)$-entry of $\Psi$ defined in \eqref{Psi}, and the error bound is uniform for $\zeta$ in a compact subset of $\Ext(\BB)\setminus D_c$ and $z \in D_c$. 
\end{thm}
One can see that Theorem \ref{Thm_case 4} corresponds to the case where $z$ moves inside the shrinking disk, and we can express the kernel in terms of the solution to the Painlev\'{e} II RHP $\Psi$. If one substitutes the limiting behavior of $\Psi$ as $\xi\rightarrow \infty$ into the result, combining the fact that $\exp(\frac{N}{2}\phi)$ is bounded when $z=b_c^*+\OO(N^{-1/3})$ (see \cite[Eq. (3.21)]{fine}),  the result in Theorem \ref{Thm_case 4} is consistent with Theorem \ref{Thm_case 3} and $|{\bf K}_{n}(z,{\zeta})|=\OO(\sqrt{N})$ also holds.

\vspace{2mm}
\textbf{Outline of the rest of the paper}
In Section \ref{sec: preparation}, we list all the tools needed for the proofs of our results, including the generalized CDI obtained in \cite{CDI}, the asymptotics of orthogonal polynomials and norming constant $h_n$ from \cite{2015,fine}, recurrence relations from \cite{fine}. In Section \ref{sec: proof}, we first simplify the generalized CDI as in Lemma \ref{lemma_simplification of CDI}, then prove Theorems \ref{Thm_case 12}, \ref{Thm_case 3} and \ref{Thm_case 4} respectively in Sections \ref{sec: proof of case 12}, \ref{sec:proof of case 3} and \ref{sec: proof of case 4}. In the \hyperref[appendix]{Appendix}, we prove the $\sqrt{N}$ bound for the kernel in Theorem \ref{sec:proof of case 3}.

\section{Preliminaries}\label{sec: preparation}

\subsection{The generalized CDI}

The generalized CDI in this model allows us to only use three orthogonal polynomials $p_{n-1}$, $p_n$, and $p_{n+1}$ to express the derivative of the correlation kernel function. Before the introduction of the CDI, we need to define
the pre-kernel $\mathcal{K}_n$ as 
\begin{equation}\label{prekernal}
\mathcal{K}_n(z,\zeta):=\mathrm{e}^{-Nz\overline{\zeta}}\sum_{j=0}^{n-1}\frac{\psi_j(z)\overline{\psi_j(\zeta)}}{h_j},
\end{equation}
where
\begin{equation}\label{psi}
\psi_n(z):=(z-a)^{Nc}p_n(z).
\end{equation}
By \eqref{kernel} and \eqref{prekernal}, the correlation kernel ${\bf K}_{n}$ and the pre-kernel ${\mathcal K}_{n}$ satisfy the following relation
\begin{equation}\label{kernel and pre}
{\bf K}_{n}(z,{\zeta})=\frac{\mathrm{e}^{Nz\overline\zeta}}{\mathrm{e}^{\frac{N}{2}|z|^2+\frac{N}{2}|\zeta|^2}}\frac{|z-a|^{Nc}|\zeta-a|^{Nc}}{(z-a)^{Nc}(\overline\zeta-a)^{Nc}}{\mathcal K}_{n}(z,{\zeta}).
    \end{equation}

\begin{thm}[The Christoffel-Darboux identity \cite{CDI}] \label{Thm_CDI}
For our model with external potential $Q$ of the form \eqref{potential}, we have the Christoffel-Darboux identity with the following form: 
\begin{align}
\begin{split}
\label{CDI}
\overline{\partial}_\zeta \mathcal{K}_n (z,\zeta)= & \mathrm{e}^{-Nz\overline{\zeta}}\frac{1}{\frac{n+Nc}{N}h_{n-1}-h_n}\overline{\partial}_\zeta \overline{\psi_{n}(\zeta)}\big(\psi_n(z)-z\psi_{n-1}(z)\big)
\\
& -\mathrm{e}^{-Nz\overline{\zeta}}\frac{p_{n+1}(a)}{p_n(a)}\frac{Nh_n/h_{n-1}}{\frac{n+Nc+1}{N}h_n-h_{n+1}}\overline{\psi_{n-1}(\zeta)}\big(\psi_{n+1}(z)-z\psi_n(z)\big).
\end{split}
\end{align}
\end{thm}
Note that the proof of the theorem in \cite[Section 3]{CDI} is constructive using only the properties of the model. Thus, it is eligible for all the cases we distinguish in later proof depending on the location of $z$ and $\zeta$.

\subsection{Asymptotics of the polynomials}
\begin{figure}[htbp]
    \centering
    \includegraphics[width=0.5\textwidth]{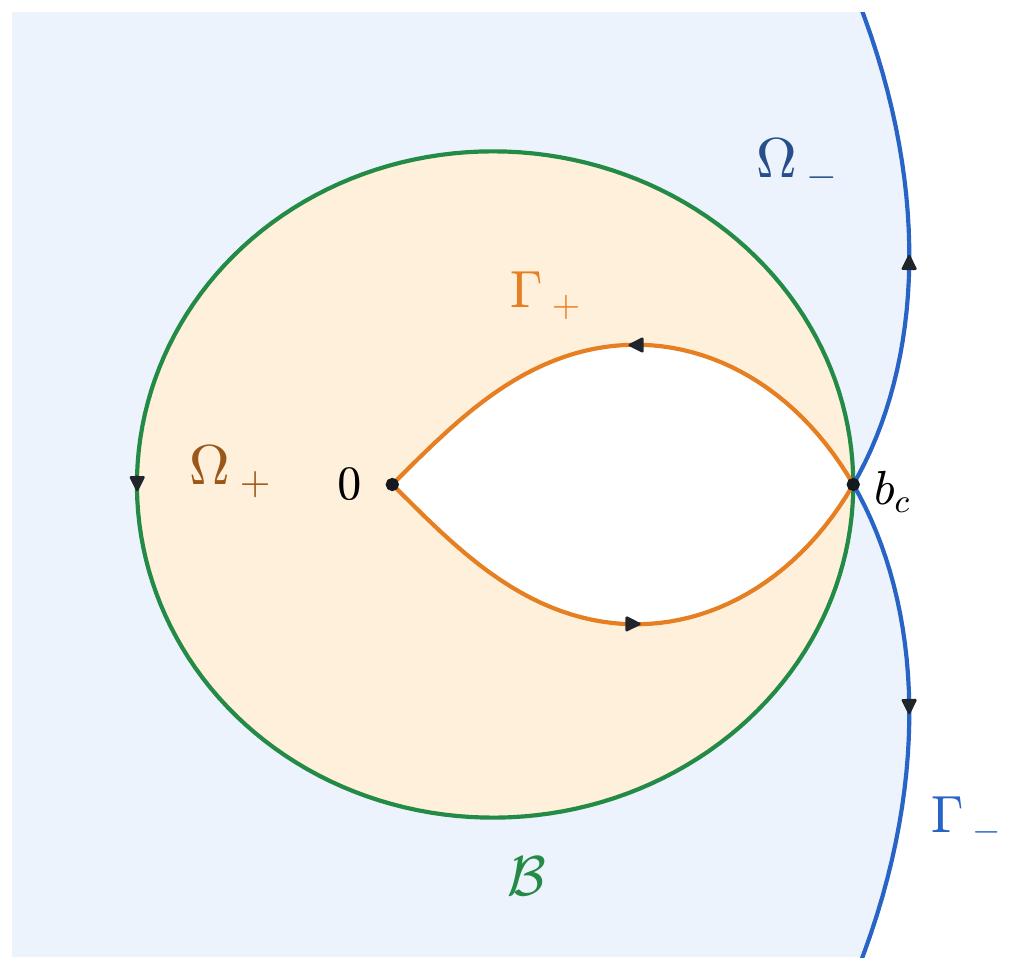}
    \caption{Plot of $\BB$ (the green line), $\Gamma_\pm$ (the orange and blue lines respectively) and $\Omega_\pm$ (the orange and blue domains respectively) when choosing $a=c=1$}
    \label{fig:RHP}  
\end{figure}

In \cite{2015}, Balogh, Bertola, Lee, and McLaughlin use the Riemann-Hilbert method to find the asymptotics of orthogonal polynomials of the model. In order to do so, we construct the following matrix-valued function 
\begin{equation}\label{Y}
  Y(z)=Y_n(z):=\begin{pmatrix}p_n(z)&\frac{1}{2\pi\mathrm{i}}\int_{\BB}\frac{p_n(w)W_n(w)}{w-z}\mathrm{d}w\\q_n(z)&\frac{1}{2\pi\mathrm{i}}\int_{\BB}\frac{q_n(w)W_n(w)}{w-z}\mathrm{d}w
  \end{pmatrix},
\end{equation}
where
\begin{equation}
W_n(z):=\frac{(z-a)^{Nc}\mathrm{e}^{-Naz}}{z^{Nc+n}}, \qquad z\in\C \ \backslash\ [0,a],
\end{equation}
and $q_n$ is the unique polynomial with degree $(n-1)$ so that
\begin{equation}
\frac{1}{2\pi\mathrm{i}}\int_{\BB}\frac{q_n(w)W_n(w)}{w-z}\mathrm{d}w=\frac{1}{z^n}\left(1+\OO\left(z^{-1}\right)\right).
\end{equation}
Then, $Y$ satisfies the following RHP:
\begin{equation}
\begin{cases}
    Y_+(z)=Y_-(z)\begin{pmatrix}
        1&W_n(z)\\
        0&1
    \end{pmatrix}, & z\in \BB,\\
    Y(z)=(I+\OO(z^{-1}))z^{n\sigma_3},& z\rightarrow\infty,\\
    Y(z) \text{ is holomorphic}, & \text{otherwise}.
\end{cases}
\end{equation}
To define the transformation of $Y$, we first introduce some curves and domains. We choose $\Gamma_+$ to be the steepest descent path from $\beta$ (defined in \eqref{b and beta}) inside $\Int(\BB)$ so that $\Re(\phi(z))<0$ on it, and $\Gamma_-$ to be the steepest descent path from $\beta$ inside $\Ext(\BB)$ so that $\Re(\phi(z))<0$ on it. $\Omega_\pm$ are open sets enclosed by $\BB$ and $\Gamma_\pm$ respectively. See Figure \ref{fig:RHP}. 
We transform $Y$ into $A$ by
\begin{equation}
A(z):=\begin{cases}
\mathrm{e}^{-\frac{tN\ell}{2}\sigma_3}Y(z)\mathrm{e}^{-tN(g(z)-\frac{\ell}{2})\sigma_3}, & z\in \C \setminus (\Omega_+\cup\Omega_-),\\
\mathrm{e}^{-\frac{tN\ell}{2}\sigma_3}Y(z)\begin{pmatrix}
       1&0\\
       -1/W_n(z)&1
    \end{pmatrix}\mathrm{e}^{-tN(g(z)-\frac{\ell}{2})\sigma_3}, & z\in \Omega_+,\\
\mathrm{e}^{-\frac{tN\ell}{2}\sigma_3}Y(z)\begin{pmatrix}
       1&0\\
       1/W_n(z)&1
    \end{pmatrix}\mathrm{e}^{-tN(g(z)-\frac{\ell}{2})\sigma_3}, & z\in \Omega_-,
\end{cases}
\end{equation}
where $g$ is given by \eqref{g}.
After this transformation, $A$ satisfies the following RHP:
\begin{equation}
\begin{cases}
A_+(z)=A_-(z)\begin{pmatrix}
       1&0\\
       \mathrm{e}^{N\phi(z)}&1
    \end{pmatrix},& z\in \Gamma_\pm,\\
A_+(z)=A_-(z)\begin{pmatrix}
       0&1\\
       -1&0
    \end{pmatrix},& z\in \BB,\\    
A(z)=I+\OO\left(z^{-1}\right),& z\rightarrow \infty,\\
A(z) \text{ is holomorphic}, & \text{otherwise}.
\end{cases}
\end{equation}
One can check that the jump of  $A$, outside $D_c$ (a fixed disk of $b_c$), converges to the jump of the global parametrix $\Phi$, which satisfies 
\begin{equation}
\begin{cases}
    \Phi_+(z)=\Phi_-(z)\begin{pmatrix}
        0&1\\
        -1&0
    \end{pmatrix}, & z\in \BB,\\
    \Phi(z)=I+\OO\big(z^{-1}\big),& z\rightarrow\infty,\\
    \Phi(z) \text{ is holomorphic}, & \text{otherwise}.
\end{cases}
\end{equation}
A solution to the above RHP is given by
\begin{equation}
\Phi(z)=\begin{cases}
I,\qquad\qquad \quad z\in \Ext(\BB),\\
\begin{pmatrix}
    0&1\\
    -1&0
\end{pmatrix},\quad z\in \Int(\BB).
\end{cases}
\end{equation}

For the points inside $D_c$, we need the univalent map
$\xi:D_c\rightarrow \C$, defined as in \eqref{xi}, to help us obtain the local parametrix. By \eqref{xi} and direct differentiation, we have
\begin{equation}\label{expansion for xi}
\frac{\xi (z)}{\mathrm{i}N^{1/3}}=r_1(z-b_c^*)+\mathcal{O}\left((z-b_c^*)^2\right), \qquad z\rightarrow b_c^*,
\end{equation}
where
\begin{equation}\label{r1 r2 r3}
r_1=-\frac{1}{\gamma_c}+\OO \Big(\frac{1}{N^{2/3}}\Big)
.
\end{equation}
Now we can introduce the local parametrix $\Pi(\xi;\hat{s})$ which satisfies
\begin{equation}
\begin{cases}
    \Pi_+(\xi;\hat{s})=\Pi_-(\xi;\hat{s}), & \xi\in \R,\\
    \Pi_+(\xi;\hat{s})=\Pi_-(\xi;\hat{s})\begin{pmatrix}
       1&0\\
       \mathrm{e}^{2\mathrm{i}(\frac{4}{3}\xi^3+\hat{s}\xi)}&1
    \end{pmatrix}
    , &  \xi\in \gamma_+,\\
    \Pi_+(\xi;\hat{s})=\Pi_-(\xi;\hat{s})\begin{pmatrix}
       1&-\mathrm{e}^{-2\mathrm{i}(\frac{4}{3}\xi^3+\hat{s}\xi)}\\
       0&1
    \end{pmatrix},&  \xi \in \gamma_-,\\
    \Pi(\xi;\hat{s})=I+\OO(\xi^{-1}),&
    \xi\rightarrow\infty,
\end{cases}
\end{equation}
where $\gamma_{\pm}$ are defined in \eqref{gamma pm}.
The solution to the above RHP can be expressed in terms of the Painlev\'{e} II RHP. Specifically, we have
\begin{equation}
    \Pi(\xi;\hat{s})=\wt{\Psi}(\xi;\hat{s})\mathrm{e}^{\mathrm{i}(\frac{4}{3}\xi^3+\hat{s}\xi)\sigma_3},
\end{equation}
where $\wt{\Psi}$ satisfies \eqref{PII RHP}.
Following a classical analysis of the RHP, one can arrive at the asymptotics of polynomials expressed using the Painlev\'{e} II transcendent. Let $q$ be the Hastings-McLeod solution of the Painlev\'{e} II equation \eqref{eq:PII} and
\begin{equation}
  \label{parameters in PV}
\begin{split}
  r(\hat{s})&:=q'(\hat{s})^2-\hat{s}q(\hat{s})^2-q(\hat{s})^4.
  \end{split}
\end{equation}

\begin{thm}[The asymptotics of $p_n$ \cite{2015,fine}]\label{Thm_fine asymptotics}
When $z$ is away from $D_c$ and $z\in \Ext(\mathcal{B})$, we have the following asymptotics, 
\begin{equation}
\begin{split}
\label{simple OP outside}
p_n(z)=\mathrm{e}^{Naz+tN\ell}\mathrm{e}^{-N\phi(z)}P_{22}^z,\quad 
q_n(z)=\mathrm{e}^{-\mathrm{i}\frac{16}{3}\xi(\beta)^3}\mathrm{e}^{Naz}\mathrm{e}^{-N\phi(z)}P_{12}^z.
\end{split}
\end{equation}

When $z$ is away from $D_c$ and $z\in \mathrm{Int}(\mathcal{B})$, we have the following asymptotics,
\begin{equation}
\begin{split}\label{simple OP inside}
p_n(z)=\mathrm{e}^{\mathrm{i}\frac{16}{3}\xi(\beta)^3}\mathrm{e}^{Naz+tN\ell}P_{21}^z,\quad 
q_n(z)=-\mathrm{e}^{Naz}P_{11}^z.
\end{split}
\end{equation}

Let $D_{\tau} := \{ z : |z - b_c^*| \leq \frac{1}{N^{\tau}} \}$ with $0 \leq \tau < \frac{1}{3}$. When $z \in D_c \setminus  D_{\tau}$, we have the following asymptotics:  
  
\begin{equation}\begin{split}  \label{simple OP Dc}
p_n(z)&=\mathrm{e}^{Naz+tN\ell}\mathrm{e}^{\mathrm{i}\frac{16}{3}\xi(\beta)^3}P_{21}^z
+\mathrm{e}^{Naz+tN\ell}\mathrm{e}^{-N\phi(z)}P_{22}^z,\\
q_n(z)&=-\mathrm{e}^{Naz}P_{11}^z+\mathrm{e}^{-\mathrm{i}\frac{16}{3}\xi(\beta)^3}\mathrm{e}^{Naz}\mathrm{e}^{-N\phi(z)}P_{12}^z.
\end{split}
\end{equation}
Here, we define
\begin{equation}\label{Pij}
\begin{split} 
  P_{11}^z & :=1-\frac{r(\hat{s})}{2 r_1 N^{1 / 3}\left(z-b_c^*\right)}+\mathcal{O}\left(\frac{1}{N^{2/3}(z-b_c^*)^2}\right), \\ 
  P_{12}^z & :=\frac{q(\hat{s})}{2 r_1 N^{1 / 3}\left(z-b_c^*\right)}+\mathcal{O}\left(\frac{1}{N^{2/3}(z-b_c^*)^2}\right), \\ 
  P_{21}^z & :=\frac{q(\hat{s})}{2 r_1 N^{1 / 3}\left(z-b_c^*\right)}+\mathcal{O}\left(\frac{1}{N^{2/3}(z-b_c^*)^2}\right), \\ 
  P_{22}^z & :=1+\frac{r(\hat{s})}{2 r_1 N^{1 / 3}\left(z-b_c^*\right)}+\mathcal{O}\left(\frac{1}{N^{2/3}(z-b_c^*)^2}\right) .\end{split}
\end{equation}
For the above three cases discussed, the error bounds in $P_{ij}^z$ are uniform over a compact subset of $\mathrm{Ext}(\mathcal{B}) \backslash D_c$, a compact subset of $\mathrm{Int}(\mathcal{B}) \backslash D_c$, and $ D_c \setminus D_{\tau}$ respectively. 

When $z\in D_c$, we have the following asymptotics,
\begin{equation}\label{OP Dc}\begin{split}
& p_{n}(z)=\mathrm{e}^{\mathrm{i} \frac{8}{3} \xi(\beta)^{3}} \mathrm{e}^{N t g(z)}\left(\mathrm{e}^{\frac{N}{2} \phi(z)}\Psi_{21}(\xi(z);\hat{s})+\mathcal{O}\big(N^{-1/3}\big)\right), \\
& q_{n}(z)=
-\mathrm{e}^{-\mathrm{i} \frac{8}{3} \xi(\beta)^{3}} \mathrm{e}^{N t(g(z)-\ell)}\left(\mathrm{e}^{\frac{N}{2} \phi(z)}\Psi_{11}(\xi(z);\hat{s})+\mathcal{O}\big(N^{-1/3}\big)\right),
\end{split}
\end{equation}
where $\Psi_{ij}$ is the $(i,j)$-entry of $\Psi$ given by \eqref{Psi}
and the error bounds are uniform over $D_{c}$.
\end{thm}
Note that when $z$ is away from $b_c$, the error terms in $P_{ij}^z$ above are simply $\OO(N^{-2/3})$. In contrast, in the third case where $z=b_c+\OO(\frac{1}{N^{\tau}})$, the error terms become $\OO\Big(\frac{1}{N^{2/3-2\tau}}\Big)$.
In the proof, we only need the leading terms of the asymptotics of the polynomials to calculate the asymptotics of the kernel. However, if we use fine asymptotics of the polynomials obtained in \cite{fine}, the asymptotics of the kernel can be made accurate to sub-leading term. Our main theorems (Theorems \ref{Thm_case 12}, \ref{Thm_case 3} and \ref{Thm_case 4}), show asymptotics of the kernel in four different cases depending on the location of $z$ and $\zeta$, by substituting asymptotics of polynomials in different regimes.
Before we introduce the recurrence relations which help us obtain the asymptotics of $p_{n\pm 1}$ and $p_{n}'$, we need a transformation of $Y_n$ defined in \eqref{Y} as shown by
\begin{equation}
\wt{Y}(z):=\wt{Y}_n(z)=Y_n(z)\begin{pmatrix}\big(\frac{z-a}{z}\big)^{Nc}\mathrm{e}^{-Naz}&0\\0&z^n\end{pmatrix}. 
\end{equation}
This transformation makes the jump for $\wt{Y}$ across $\BB$ constant.  To be specific, $\wt{Y}$ satisfies that

\begin{equation}
\begin{cases}
    \wt{Y}_+(z)=\wt{Y}_-(z)\begin{pmatrix}
        1&1\\
        0&1
    \end{pmatrix}, & z\in \BB,\\
    \wt{Y}_+(z)=\wt{Y}_-(z)\begin{pmatrix}
        \mathrm{e}^{2Nc\pi \mathrm{i}}&0\\
        0&1
    \end{pmatrix}, & z\in (0,a),\\
    \wt{Y}(z)=\left(I+\OO(z^{-1})\right)
    \begin{pmatrix}
       \left(\frac{z-a}{z}\right)^{Nc} \frac{z^n}{\mathrm{e}^{Naz}}&0\\
        0&1
    \end{pmatrix}
    ,& z\rightarrow\infty,\\
    \wt{Y}(z) \text{ is holomorphic}, & \text{otherwise}.
\end{cases}
\end{equation}
Let us write the asymptotics of $\wt{Y}$ as follows
\begin{equation}
  \wt{Y}(z)=\Bigg(I+\frac{1}{z}\begin{pmatrix}a_n&b_n\\c_n&d_n\end{pmatrix}+\OO\Big(\frac{1}{z^2}\Big)\Bigg)\begin{pmatrix}\big(\frac{z-a}{z}\big)^{Nc}z^n\mathrm{e}^{-Naz}&0\\0&z^n\end{pmatrix}, \ z\rightarrow\infty,
\end{equation}
\begin{equation}
\wt{Y}(z)=\begin{pmatrix}\alpha_n&\beta_n\\\gamma_n&\eta_n\end{pmatrix}\big(I+\OO(z)\big)\begin{pmatrix}\big(\frac{z-a}{z}\big)^{Nc}\mathrm{e}^{-Naz}&0\\0&z^n\end{pmatrix}, \ z\rightarrow 0,
\end{equation}
we have asymptotics of these parameters as
\begin{equation}\begin{split}\label{alpha,beta,gamma}
\qquad\alpha_n&=p_n(0)=\mathrm{e}^{i\frac{16}{3}\xi(\beta)^3}\mathrm{e}^{tN\ell}\left(\frac{q(\hat{s})\gamma_c}{2b_cN^{1/3}}+\mathcal{O}\Big(\frac{1}{N^{2/3}}\Big)\right),\\
\beta_n&=[Y_n(0)]_{12}=1+\frac{r(\hat{s})\gamma_c}{2b_cN^{1/3}}+\mathcal{O}\Big(\frac{1}{N^{2/3}}\Big),\\
\gamma_n&=q_n(0)=-\left(1-\frac{r(\hat{s})\gamma_c}{2b_cN^{1/3}}+\mathcal{O}\Big(\frac{1}{N^{2/3}}\Big)\right),\\
b_n&=\lim_{z\rightarrow \infty}z^{n+1}[Y_n(z)]_{12}=\mathrm{e}^{i\frac{16}{3}\xi(\beta)^3}\mathrm{e}^{tN\ell}\left(\frac{q(\hat{s})\gamma_c}{2N^{1/3}}+\mathcal{O}\Big(\frac{1}{N^{2/3}}\Big)\right).
\end{split}\end{equation}
\begin{thm}[The recurrence relations \cite{fine}]\label{Thm_recurrence relations} 
The following identities hold:
\begin{align}
\label{p n-1}\qquad  \ p_{n-1}(z)&=\frac{1}{z}\big(p_n(z)-\frac{\alpha_n}{\gamma_n}q_n(z)\big),\\
\label{p n+1}\qquad  \ p_{n+1}(z)&=\Big(z+\frac{b_n(1+\beta_n\gamma_n)}{\alpha_n\beta_n}\Big)p_n(z)-b_nq_n(z),\\
\label{derivative}\qquad \ \frac{p_n'(z)}{N}&=\Big(\frac{t+(c+t)\beta_n\gamma_n}{z-a}-\frac{(c+t)\beta_n\gamma_n}{z}\Big)p_n(z)+\Big(\frac{(c+t)\beta_n\alpha_n}{z}+\frac{ab_n-(c+t)\beta_n\alpha_n}{z-a}\Big)q_n(z),\\
\label{h_n}\qquad \ h_n&=\frac{\Gamma(Nc+n+1)}{N^{Nc+n+1}}\beta_n.
\end{align}
Additionally, the recurrence relations for $\alpha_n$,$\beta_n$,$\gamma_n$ are given by
\begin{equation}\label{recurrence for scalars}
\begin{split}
\qquad a_{n+1}&=a_n+\frac{b_n(1+\beta_n\gamma_n)}{\alpha_n\beta_n},\qquad\alpha_{n+1}=\frac{b_n}{\beta_n},\qquad 
\gamma_{n+1}=-\frac{1}{\beta_n},\\
b_{n+1}&=\frac{(1+n+a^2N)b_n}{aN}+\frac{(Nc+n)\alpha_n\beta_n}{N}+\frac{b_n^2(1+\beta_n\gamma_n)}{\alpha_n\beta_n},\\
b_{n-1}&=\alpha_n\beta_{n-1}=-\frac{\alpha_n}{\gamma_n},\\
\beta_{n+1}&=\frac{\tilde{c}_n}{(1+Nc+n)((Nc+n)\alpha_n\beta_n-aNb_n)\alpha_n^2\beta_n},
\end{split}
\end{equation}
where $\tilde{c}_n$ is a scalar that can be written in terms of $\alpha_n$, $\beta_n$ and $\gamma_n$.
\end{thm}
In \eqref{h_n}, the missing factor of $\pi$ (compared with \cite[Eq. (2.59)]{fine}) arises from our use of the normalized area measure $\frac{\mathrm{d}x\wedge\mathrm{d}y}{\pi}$ (see \eqref{area measure}) instead of $\mathrm{d}x\wedge\mathrm{d}y$.
All the above recurrence relations help obtain the asymptotic behavior of $p_n'$, $p_{n-1}$ and $p_{n+1}$.

\section{Proof of the results}\label{sec: proof}

\subsection{Simplification of CDI}\label{sec:Simplification of CDI}
To simplify the CDI \eqref{CDI}, we divide the formula into two parts, in the same way in \cite{fine}, as
\begin{align}\label{division for CDI}
&\overline{\partial}_\zeta \mathcal{K}_n (z,\zeta)=  \uppercase\expandafter{\romannumeral1}_n-\uppercase\expandafter{\romannumeral2}_n,\\
&\uppercase\expandafter{\romannumeral1}_n:=\mathrm{e}^{-Nz\overline{\zeta}}\frac{1}{\frac{n+Nc}{N}h_{n-1}-h_n}\overline{\partial}_\zeta \overline{\psi_{n}(\zeta)}\big(\psi_n(z)-z\psi_{n-1}(z)\big),\\
&\uppercase\expandafter{\romannumeral2}_n:= \mathrm{e}^{-Nz\overline{\zeta}}\frac{p_{n+1}(a)}{p_n(a)}\frac{Nh_n/h_{n-1}}{\frac{n+Nc+1}{N}h_n-h_{n+1}}\overline{\psi_{n-1}(\zeta)}\big(\psi_{n+1}(z)-z\psi_n(z)\big).
\end{align}
For convenience of the proof, we first substitute the recurrence relations in Theorem \ref{Thm_recurrence relations} into CDI \eqref{CDI} to replace all polynomials and scalars with subscript $n\pm 1$ by those with subscript $n$.
\begin{lem} \label{lemma_simplification of CDI}
The two parts in \eqref{division for CDI} can be simplified as
\begin{align}
\uppercase\expandafter{\romannumeral1}_n&=-\mathrm{e}^{-Nz\overline{\zeta}}(z-a)^{Nc}\overline{(\zeta-a)^{Nc}}\frac{N^{Nc+n+2}\alpha_n}{\Gamma(Nc+n+1)(1+\beta_n\gamma_n)} \Bigg(\left(\frac{(c+t)(1+\beta_n\gamma_n)}{\zeta-a}-\frac{(c+t)\beta_n\gamma_n}{\zeta}\right)p_n(\zeta)\\
 &\qquad +\left(\frac{(c+t)\beta_n\alpha_n}{\zeta}+\frac{ab_n-(c+t)\beta_n\alpha_n}{\zeta-a}\right)q_n(\zeta)\Bigg)^*q_n(z),\\
 \uppercase\expandafter{\romannumeral2}_n&=\mathrm{e}^{-Nz\overline{\zeta}}(z-a)^{Nc}\overline{(\zeta-a)^{Nc}}\frac{1}{\overline{\zeta}}\left(a+\frac{b_n(1+\beta_n\gamma_n)}{\alpha_n\beta_n}-b_n\frac{q_n(a)}{p_n(a)}\right)\frac{(Nc+n)N^{Nc+n+2}\beta_n\gamma_n}{\Gamma(Nc+n+2)(\beta_{n+1}-\beta_{n})}\\
&\qquad\times\overline{\left(p_n(\zeta)-\frac{\alpha_n}{\gamma_n}q_n(\zeta)\right)}b_n\Big(\frac{1+\beta_n\gamma_n}{\alpha_n\beta_n}p_n(z)-q_n(z)\Big).
\end{align}
Here, `$*$' denotes the complex conjugate, and this notation will be maintained throughout.
\end{lem}
\begin{proof}
Let us start with $\uppercase\expandafter{\romannumeral1}_n$. We first substitute the expression \eqref{psi} for $\psi_n$ and $\psi_{n-1}$ into $\uppercase\expandafter{\romannumeral1}_n$, and get
\begin{equation}
\uppercase\expandafter{\romannumeral1}_n=\mathrm{e}^{-Nz\overline{\zeta}}\frac{1}{\frac{n+Nc}{N}h_{n-1}-h_n}\overline{\partial}_\zeta \overline{\Big((\zeta-a)^{Nc}p_n(\zeta)\Big)}\big((z-a)^{Nc}p_n(z)-z(z-a)^{Nc}p_{n-1}(z)\big).
\end{equation}
Using the relation between $p_{n-1}$ and $p_n$ in \eqref{p n-1}, we have
\begin{equation}
\uppercase\expandafter{\romannumeral1}_n
=\mathrm{e}^{-Nz\overline{\zeta}}\frac{1}{\frac{n+Nc}{N}h_{n-1}-h_n}\overline{\partial}_\zeta \overline{\Big((\zeta-a)^{Nc}p_n(\zeta)\Big)}(z-a)^{Nc}\frac{\alpha_n}{\gamma_n}q_n(z).
\end{equation}
By \eqref{h_n}, we substitute the expressions for $h_n$ and $h_{n-1}$ into the identity and obtain
\begin{equation}
\uppercase\expandafter{\romannumeral1}_n
=\mathrm{e}^{-Nz\overline{\zeta}}
\frac{1}{\frac{\Gamma(Nc+n+1)}{N^{Nc+n+1}}(\beta_{n-1}-\beta_n)}\overline{\partial}_\zeta \overline{\Big((\zeta-a)^{Nc}p_n(\zeta)\Big)}(z-a)^{Nc}\frac{\alpha_n}{\gamma_n}q_n(z).
\end{equation}
By \eqref{recurrence for scalars}, we replace $\beta_{n-1}$ with $\gamma_n$ and then simplify the identity:
\begin{align}\label{nobody 0}
\uppercase\expandafter{\romannumeral1}_n=-\mathrm{e}^{-Nz\overline{\zeta}}\frac{N^{Nc+n+1}\alpha_n}{\Gamma(Nc+n+1)(1+\beta_n\gamma_n)}\overline{\partial}_\zeta \overline{\Big((\zeta-a)^{Nc}p_n(\zeta)\Big)}(z-a)^{Nc}q_n(z).
\end{align}
For the derivative part, we have
\begin{equation}
\partial_\zeta\Big( (\zeta-a)^{Nc}p_n(\zeta)\Big)=N\left(cp_n(\zeta)+(\zeta-a)\frac{p_n'(\zeta)}{N}\right)(\zeta-a)^{Nc-1}.
\end{equation}
By \eqref{derivative}, after substituting the derivative of $p_n^{\prime}$, the above identity can be written as 
\begin{equation}\begin{split}
    \partial_\zeta\Big( (\zeta-a)^{Nc}p_n(\zeta)\Big)&=
  N\Bigg(\left(\frac{(c+t)(1+\beta_n\gamma_n)}{\zeta-a}-\frac{(c+t)\beta_n\gamma_n}{\zeta}\right)p_n(\zeta)\\
 &\qquad +\left(\frac{(c+t)\beta_n\alpha_n}{\zeta}+\frac{ab_n-(c+t)\beta_n\alpha_n}{\zeta-a}\right)q_n(\zeta)\Bigg)(\zeta-a)^{Nc}.
\end{split}
\end{equation}
We substitute the above expression for the derivative part in \eqref{nobody 0} and obtain
\begin{equation}\begin{split}
\uppercase\expandafter{\romannumeral1}_n&=-\mathrm{e}^{-Nz\overline{\zeta}}\frac{N^{Nc+n+2}\alpha_n}{\Gamma(Nc+n+1)(1+\beta_n\gamma_n)} \Bigg(\left(\frac{(c+t)(1+\beta_n\gamma_n)}{\zeta-a}-\frac{(c+t)\beta_n\gamma_n}{\zeta}\right)p_n(\zeta)\\
 &\qquad +\left(\frac{(c+t)\beta_n\alpha_n}{\zeta}+\frac{ab_n-(c+t)\beta_n\alpha_n}{\zeta-a}\right)q_n(\zeta)\Bigg)^*\overline{(\zeta-a)^{Nc}}(z-a)^{Nc}q_n(z).
\end{split}\end{equation}
Changing the order of terms, we get exactly the first identity in the lemma.

Similarly, we calculate part $\uppercase\expandafter{\romannumeral2}_n$. By \eqref{psi}, we have
\begin{equation}
\uppercase\expandafter{\romannumeral2}_n=\mathrm{e}^{-Nz\overline{\zeta}}\frac{p_{n+1}(a)}{p_n(a)}\frac{Nh_n/h_{n-1}}{\frac{n+Nc+1}{N}h_n-h_{n+1}}\overline{(\zeta-a)^{Nc}p_{n-1}(\zeta)}(z-a)^{Nc}\big(p_{n+1}(z)-zp_n(z)\big).
\end{equation}
Using \eqref{p n-1} and \eqref{p n+1} to substitute $p_{n+1}$ and $p_{n-1}$, we have
\begin{equation}
\uppercase\expandafter{\romannumeral2}_n=\mathrm{e}^{-Nz\overline{\zeta}}(z-a)^{Nc}\overline{(\zeta-a)^{Nc}}\frac{1}{\overline{\zeta}}\frac{p_{n+1}(a)}{p_n(a)}\frac{Nh_n/h_{n-1}}{\frac{n+Nc+1}{N}h_n-h_{n+1}}\overline{\left(p_n(\zeta)-\frac{\alpha_n}{\gamma_n}q_n(\zeta)\right)}b_n\Big(\frac{1+\beta_n\gamma_n}{\alpha_n\beta_n}p_n(z)-q_n(z)\Big).
\end{equation}
It follows after substituting \eqref{p n+1} for $p_{n+1}(a)$ that
\begin{equation}
\frac{p_{n+1}(a)}{p_n(a)}=a+\frac{b_n(1+\beta_n\gamma_n)}{\alpha_n\beta_n}-b_n\frac{q_n(a)}{p_n(a)}.
\end{equation}
Using \eqref{h_n} for $h_n$, we have
\begin{equation}
  \frac{h_n}{h_{n-1}}=\frac{\frac{\Gamma(Nc+n+1)}{N^{Nc+n+1}}\beta_n}{\frac{\Gamma(Nc+n)}{N^{Nc+n}}\beta_{n-1}}=\frac{(Nc+n)\beta_n}{N\beta_{n-1}},
\end{equation}
and
\begin{equation}
\frac{Nh_n/h_{n-1}}{\frac{n+Nc+1}{N}h_n-h_{n+1}}=-\frac{(Nc+n)N^{Nc+n+2}\beta_n/\beta_{n-1}}{\Gamma(Nc+n+2)(\beta_{n+1}-\beta_{n})}.
\end{equation}
Combining the above four identities, we have
\begin{equation}
\begin{split}
\uppercase\expandafter{\romannumeral2}_n=&-\mathrm{e}^{-Nz\overline{\zeta}}(z-a)^{Nc}\overline{(\zeta-a)^{Nc}}\frac{1}{\overline{\zeta}}\left(a+\frac{b_n(1+\beta_n\gamma_n)}{\alpha_n\beta_n}-b_n\frac{q_n(a)}{p_n(a)}\right)\frac{(Nc+n)N^{Nc+n+2}\beta_n/\beta_{n-1}}{\Gamma(Nc+n+2)(\beta_{n+1}-\beta_{n})}\\
&\qquad\times\overline{\left(p_n(\zeta)-\frac{\alpha_n}{\gamma_n}q_n(\zeta)\right)}b_n\left(\frac{1+\beta_n\gamma_n}{\alpha_n\beta_n}p_n(z)-q_n(z)\right).
\end{split}
\end{equation}
Using \eqref{recurrence for scalars} to substitute $\beta_{n-1}$ by $-1/\gamma_n$, we have
\begin{equation}
\begin{split}
\uppercase\expandafter{\romannumeral2}_n=&\ \mathrm{e}^{-Nz\overline{\zeta}}(z-a)^{Nc}\overline{(\zeta-a)^{Nc}}\frac{1}{\overline{\zeta}}\left(a+\frac{b_n(1+\beta_n\gamma_n)}{\alpha_n\beta_n}-b_n\frac{q_n(a)}{p_n(a)}\right)\frac{(Nc+n)N^{Nc+n+2}\beta_n\gamma_n}{\Gamma(Nc+n+2)(\beta_{n+1}-\beta_{n})}\\
&\qquad\times\overline{\left(p_n(\zeta)-\frac{\alpha_n}{\gamma_n}q_n(\zeta)\right)}b_n\left(\frac{1+\beta_n\gamma_n}{\alpha_n\beta_n}p_n(z)-q_n(z)\right).
\end{split}
\end{equation}
This gives the second identity in our lemma and ends the proof.
\end{proof}
We can rewrite the two identities in Lemma \ref{lemma_simplification of CDI} as

\begin{equation}\label{nobody 3}
  \begin{split}
\uppercase\expandafter{\romannumeral1}_n&= -\wh{Q}\frac{N\alpha_n}{1+\beta_n\gamma_n}\frac{q_n(z)}{\mathrm{e}^{Naz}\mathrm{e}^{\mathrm{i}\frac{16}{3}\xi(\beta)^3}\mathrm{e}^{tN\ell}}
\Bigg(\left(\frac{(c+t)(1+\beta_n\gamma_n)}{\zeta-a}-\frac{(c+t)\beta_n\gamma_n}{\zeta}\right)\frac{p_n(\zeta)}{\mathrm{e}^{Na\zeta}\mathrm{e}^{\mathrm{i}\frac{16}{3}\xi(\beta)^3}\mathrm{e}^{tN\ell}}\\
 &\qquad +\left(\frac{(c+t)\beta_n\alpha_n}{\zeta}+\frac{ab_n-(c+t)\beta_n\alpha_n}{\zeta-a}\right)\frac{q_n(\zeta)}{\mathrm{e}^{Na\zeta}\mathrm{e}^{\mathrm{i}\frac{16}{3}\xi(\beta)^3}\mathrm{e}^{tN\ell}}\Bigg)^* ,
   \end{split}
\end{equation}
\begin{equation}\label{nobody 4}
  \begin{split}
\uppercase\expandafter{\romannumeral2}_n&= \wh{Q}\left(a+\frac{b_n(1+\beta_n\gamma_n)}{\alpha_n\beta_n}-b_n\frac{q_n(a)}{p_n(a)}\right)\frac{(Nc+n)N\beta_n\gamma_n}{(Nc+n+1)(\beta_{n+1}-\beta_{n})}\\
&\qquad \times b_n\left(\frac{1+\beta_n\gamma_n}{\alpha_n\beta_n}\frac{p_n(z)}{\mathrm{e}^{Naz}\mathrm{e}^{\mathrm{i}\frac{16}{3}\xi(\beta)^3}\mathrm{e}^{tN\ell}}-\frac{q_n(z)}{\mathrm{e}^{Naz}\mathrm{e}^{\mathrm{i}\frac{16}{3}\xi(\beta)^3}\mathrm{e}^{tN\ell}}\right)\\
&\qquad \times \frac{1}{\overline{\zeta}}\left(\frac{p_n(\zeta)}{\mathrm{e}^{Na\zeta}\mathrm{e}^{\mathrm{i}\frac{16}{3}\xi(\beta)^3}\mathrm{e}^{tN\ell}}-\frac{\alpha_n}{\gamma_n}\frac{q_n(\zeta)}{\mathrm{e}^{Na\zeta}\mathrm{e}^{\mathrm{i}\frac{16}{3}\xi(\beta)^3}\mathrm{e}^{tN\ell}}\right)^*,
  \end{split}
\end{equation}
where $\wh{Q}$ is the common factor defined as
\begin{equation}\label{Q hat}
\wh{Q}=\wh{Q}_{z,\zeta,N}:=\mathrm{e}^{-Nz\bar{\zeta}}\frac{N^{Nc+n+1}}{\Gamma(Nc+n+1)}(z-a)^{Nc}\mathrm{e}^{Naz}\mathrm{e}^{\mathrm{i}\frac{16}{3}\xi(\beta)^3}\mathrm{e}^{tN\ell}\Big((\zeta-a)^{Nc}\mathrm{e}^{Na\zeta}\mathrm{e}^{\mathrm{i}\frac{16}{3}\xi(\beta)^3}\mathrm{e}^{tN\ell}\Big)^*.
\end{equation}
With the help of the asymptotic behavior of the Gamma function,
\begin{equation}\label{stirling}
\Gamma(z)=\frac{z^z}{\mathrm{e}^z}\sqrt{\frac{2\pi}{z}}\Big(1+\mathcal{O}\big(z^{-1}\big)\Big), \ z\to \infty,
\end{equation}
and the ratio between $n$ and $N$ in \eqref{n and N}, we have
\begin{equation}
  \frac{N^{Nc+n+1}}{\Gamma(Nc+n+1)}=\Big(\frac{\mathrm{e}N}{N(c+t)+1}\Big)^{N(c+t)+1}\sqrt{\frac{N(c+t)+1}{2\pi}}\Big(1+\mathcal{O}\big(N^{-1}\big)\Big).
\end{equation}
The large $N$ expansion of this identity leads to 
\begin{equation}\label{nobody 25}
  \frac{N^{Nc+n+1}}{\Gamma(Nc+n+1)}=\Big(\frac{\mathrm{e}}{c+t}\Big)^{N(c+t)}\frac{1}{c+t}\sqrt{\frac{N(c+t)}{2\pi}}\Big(1+\mathcal{O}\big(N^{-1}\big)\Big).
\end{equation}
Plugging the above identity into \eqref{Q hat}, we have
\begin{equation}\begin{split} \label{nobody 9}
\wh{Q}&=\mathrm{e}^{-Nz\bar{\zeta}}\Big(\frac{\mathrm{e}}{c+t}\Big)^{N(c+t)}\frac{1}{c+t}\sqrt{\frac{N(c+t)}{2\pi}}(z-a)^{Nc}\mathrm{e}^{Naz}\mathrm{e}^{\mathrm{i}\frac{16}{3}\xi(\beta)^3}\mathrm{e}^{tN\ell}\\
&\qquad\times\Big((\zeta-a)^{Nc}\mathrm{e}^{Na\zeta}\mathrm{e}^{\mathrm{i}\frac{16}{3}\xi(\beta)^3}\mathrm{e}^{tN\ell}\Big)^*\Big(1+\mathcal{O}\big(N^{-1}\big)\Big).
\end{split}
\end{equation}
By \eqref{nobody 3} and \eqref{nobody 4}, we have
\begin{equation}\begin{split}
  \frac{\uppercase\expandafter{\romannumeral1}_n}{\wh{Q}}&=-\frac{N\alpha_n}{1+\beta_n\gamma_n}\frac{q_n(z)}{\mathrm{e}^{Naz}\mathrm{e}^{\mathrm{i}\frac{16}{3}\xi(\beta)^3}\mathrm{e}^{tN\ell}}
\Bigg(\Big(\frac{(c+t)(1+\beta_n\gamma_n)}{\zeta-a}-\frac{(c+t)\beta_n\gamma_n}{\zeta}\Big)\frac{p_n(\zeta)}{\mathrm{e}^{Na\zeta}\mathrm{e}^{\mathrm{i}\frac{16}{3}\xi(\beta)^3}\mathrm{e}^{tN\ell}}\\
 &\qquad +\Big(\frac{(c+t)\beta_n\alpha_n}{\zeta}+\frac{ab_n-(c+t)\beta_n\alpha_n}{\zeta-a}\Big)\frac{q_n(\zeta)}{\mathrm{e}^{Na\zeta}\mathrm{e}^{\mathrm{i}\frac{16}{3}\xi(\beta)^3}\mathrm{e}^{tN\ell}}\Bigg)^*,
\end{split}
\end{equation}
and
\begin{equation}\begin{split}
  \frac{\uppercase\expandafter{\romannumeral2}_n}{\wh{Q}}&=\Big(a+\frac{b_n(1+\beta_n\gamma_n)}{\alpha_n\beta_n}-b_n\frac{q_n(a)}{p_n(a)}\Big)\frac{(Nc+n)N\beta_n\gamma_n}{(Nc+n+1)(\beta_{n+1}-\beta_{n})}\\
&\qquad \times b_n\Big(\frac{1+\beta_n\gamma_n}{\alpha_n\beta_n}\frac{p_n(z)}{\mathrm{e}^{Naz}\mathrm{e}^{\mathrm{i}\frac{16}{3}\xi(\beta)^3}\mathrm{e}^{tN\ell}}-\frac{q_n(z)}{\mathrm{e}^{Naz}\mathrm{e}^{\mathrm{i}\frac{16}{3}\xi(\beta)^3}\mathrm{e}^{tN\ell}}\Big)\\
&\qquad \times \frac{1}{\overline{\zeta}}\Big(\frac{p_n(\zeta)}{\mathrm{e}^{Na\zeta}\mathrm{e}^{\mathrm{i}\frac{16}{3}\xi(\beta)^3}\mathrm{e}^{tN\ell}}-\frac{\alpha_n}{\gamma_n}\frac{q_n(\zeta)}{\mathrm{e}^{Na\zeta}\mathrm{e}^{\mathrm{i}\frac{16}{3}\xi(\beta)^3}\mathrm{e}^{tN\ell}}\Big)^*.
\end{split}
\end{equation}
After calculating the difference between the above two identities, we have
\begin{equation}\begin{split}\label{somebody}
  \frac{\uppercase\expandafter{\romannumeral1}_n}{\wh{Q}}-\frac{\uppercase\expandafter{\romannumeral2}_n}{\wh{Q}}&=-\mathcal{C}_1\frac{q_n(z)}{\mathrm{e}^{Naz}}\Big(\frac{p_n(\zeta)}{\mathrm{e}^{Na\zeta}\mathrm{e}^{\mathrm{i}\frac{16}{3}\xi^3(\beta)}\mathrm{e}^{tN\ell}}\Big)^*-\mathcal{C}_2\frac{q_n(z)}{\mathrm{e}^{Naz}}\Big(\frac{q_n(\zeta)}{\mathrm{e}^{Na\zeta}}\Big)^*\\
  &\qquad -\mathcal{C}_3\frac{p_n(z)}{\mathrm{e}^{Naz}\mathrm{e}^{\mathrm{i}\frac{16}{3}\xi^3(\beta)}\mathrm{e}^{tN\ell}}\Big(\frac{p_n(\zeta)}{\mathrm{e}^{Na\zeta}\mathrm{e}^{\mathrm{i}\frac{16}{3}\xi(\beta)^3}\mathrm{e}^{tN\ell}}\Big)^*+\mathcal{C}_4\frac{p_n(z)}{\mathrm{e}^{Naz}\mathrm{e}^{\mathrm{i}\frac{16}{3}\xi^3(\beta)}\mathrm{e}^{tN\ell}}\Big(\frac{q_n(\zeta)}{\mathrm{e}^{Na\zeta}}\Big)^*,
\end{split}
\end{equation}
where
\begin{equation}\begin{split}\label{Def Cij}
\mathcal{C}_1:= &\ \frac{1}{\mathrm{e}^{\mathrm{i} \frac{16}{3} \xi(\beta)^3} \mathrm{e}^{t N \ell}} \frac{N \alpha_n}{1+\beta_n \gamma_n}\left((c+t)\left(\frac{1+\beta_n \gamma_n}{\zeta-a}-\frac{\beta_n \gamma_n}{\zeta}\right)\right)^* \\
& -\frac{N(N c+n)}{N c+n+1}\left(a+\frac{b_n\left(1+\beta_n \gamma_n\right)}{\alpha_n \beta_n}-b_n \frac{q_n(a)}{p_n(a)}\right) \frac{\beta_n \gamma_n}{\left(\beta_{n+1}-\beta_n\right)} \frac{b_n}{\mathrm{e}^{\mathrm{i} \frac{16}{3} \xi(\beta)^3} \mathrm{e}^{t N \ell}} \frac{1}{\bar{\zeta}}, \\
\mathcal{C}_2:= & \ \frac{N(N c+n)}{N c+n+1}\left(a+\frac{b_n\left(1+\beta_n \gamma_n\right)}{\alpha_n \beta_n}-b_n \frac{q_n(a)}{p_n(a)}\right) \frac{\beta_n \gamma_n}{\beta_{n+1}-\beta_n} \frac{1}{\bar{\zeta}} \frac{b_n}{\mathrm{e}^{\mathrm{i} \frac{16}{3} \xi(\beta)^3} \mathrm{e}^{t N \ell}}\left(\frac{\alpha_n}{\gamma_n \mathrm{e}^{\mathrm{i} \frac{16}{3} \xi(\beta)^3} \mathrm{e}^{t N \ell}}\right)^* \\
& +\frac{1}{\mathrm{e}^{\mathrm{i} \frac{16}{3} \xi(\beta)^3} \mathrm{e}^{t N \ell}} \frac{N \alpha_n}{1+\beta_n \gamma_n}\left(\frac{1}{\mathrm{e}^{\mathrm{i} \frac{16}{3} \xi(\beta)^3} \mathrm{e}^{t N \ell}}\left(\frac{(c+t) \beta_n \alpha_n}{\zeta}+\frac{a b_n-(c+t) \beta_n \alpha_n}{\zeta-a}\right)\right)^*, \\
\mathcal{C}_3:= &\ \frac{N(N c+n)}{N c+n+1}\left(a+\frac{b_n\left(1+\beta_n \gamma_n\right)}{\alpha_n \beta_n}-b_n \frac{q_n(a)}{p_n(a)}\right) \frac{\beta_n \gamma_n}{\beta_{n+1}-\beta_n} \frac{1}{\bar{\zeta}} \frac{b_n\left(1+\beta_n \gamma_n\right)}{\alpha_n \beta_n}, \\
\mathcal{C}_4:= & \ \mathcal{C}_3\left(\frac{\alpha_n}{\gamma_n \mathrm{e}^{\mathrm{i} \frac{16}{3} \xi(\beta)^3} \mathrm{e}^{t N \ell}}\right)^*.
\end{split}\end{equation}
It has been calculated in \cite[Sect. 5.1]{fine}, using \eqref{alpha,beta,gamma} that
\begin{align}\label{C asymptotics}
\mathcal{C}_1=\OO(N^{2/3}),\quad
\mathcal{C}_2=-\frac{Nb_c\sqrt{c}}{\bar{\zeta}-a}+\OO(N^{2/3}),\quad
\mathcal{C}_3=\frac{Nb_c^2}{\bar{\zeta}}+\OO(N^{2/3}),\quad
\mathcal{C}_4=\OO(N^{2/3}).
\end{align}
Note that in this section \ref{sec:Simplification of CDI}, all calculations are not related to the location of $z$ and $\zeta$, which means that the above results are eligible in all the cases we intend to investigate in Theorems \ref{Thm_case 12}, \ref{Thm_case 3} and \ref{Thm_case 4}.

\subsection{Proof of Theorem \ref{Thm_case 12}}
\label{sec: proof of case 12}

In this proof, we deal with two cases as listed below.

Exterior case: $z,\zeta \in \mathrm{Ext}(\mathcal{B}) \backslash D_c$,

Interior case: $z,\zeta \in \mathrm{Int}(\mathcal{B}) \backslash D_c$.

The whole proof consists of two steps. The first step is to substitute the asymptotics of polynomials and scalars in Theorems \ref{Thm_fine asymptotics} and \ref{Thm_recurrence relations} into the CDI and to get the asymptotics of the derivative of the pre-kernel. In the second step, we integrate the derivative and obtain the asymptotics of the kernel.
\subsubsection{Proof of the exterior case}\label{sec:proof of the outside case}
\begin{proof}
Now we need to plug the asymptotics of polynomials into \eqref{somebody}. Let us start with the exterior case where $z,\zeta \in \mathrm{Ext}(\mathcal{B}) \backslash D_c$. By the asymptotics of polynomials \eqref{simple OP outside} in this case, we have
\begin{align}
\frac{q_n(z)}{\mathrm{e}^{Naz}}\Big(\frac{p_n(\zeta)}{\mathrm{e}^{Na\zeta}\mathrm{e}^{-\mathrm{i}\frac{16}{3}\xi^3(\beta)}\mathrm{e}^{tN\ell}}\Big)^*&=\left(\mathrm{e}^{-\mathrm{i}\frac{16}{3}\xi^3(\beta)}\mathrm{e}^{-N\phi(z)}P_{12}^z\right)\left(\mathrm{e}^{-\mathrm{i}\frac{16}{3}\xi^3(\beta)}\mathrm{e}^{-N\phi(\zeta)}P_{22}^{\zeta}\right)^*,\\
\frac{q_n(z)}{\mathrm{e}^{Naz}}\Big(\frac{q_n(\zeta)}{\mathrm{e}^{Na\zeta}}\Big)^*&=\left(\mathrm{e}^{-\mathrm{i}\frac{16}{3}\xi^3(\beta)}\mathrm{e}^{-N\phi(z)}P_{12}^z\right)\left(\mathrm{e}^{-\mathrm{i}\frac{16}{3}\xi^3(\beta)}\mathrm{e}^{-N\phi(\zeta)}P_{12}^\zeta\right)^*,\\
\frac{p_n(z)}{\mathrm{e}^{Naz}\mathrm{e}^{\mathrm{i}\frac{16}{3}\xi^3(\beta)}\mathrm{e}^{tN\ell}}\Big(\frac{p_n(\zeta)}{\mathrm{e}^{Na\zeta}\mathrm{e}^{\mathrm{i}\frac{16}{3}\xi(\beta)^3}\mathrm{e}^{tN\ell}}\Big)^*&=\left(\mathrm{e}^{-\mathrm{i}\frac{16}{3}\xi^3(\beta)}\mathrm{e}^{-N\phi(z)}P_{22}^{z}\right)\left(\mathrm{e}^{-\mathrm{i}\frac{16}{3}\xi^3(\beta)}\mathrm{e}^{-N\phi(\zeta)}P_{22}^{\zeta}\right)^*,\\
\frac{p_n(z)}{\mathrm{e}^{Naz}\mathrm{e}^{\mathrm{i}\frac{16}{3}\xi^3(\beta)}\mathrm{e}^{tN\ell}}\Big(\frac{q_n(\zeta)}{\mathrm{e}^{Na\zeta}}\Big)^*&=\left(\mathrm{e}^{-\mathrm{i}\frac{16}{3}\xi^3(\beta)}\mathrm{e}^{-N\phi(z)}P_{22}^{z}\right)\left(\mathrm{e}^{-\mathrm{i}\frac{16}{3}\xi^3(\beta)}\mathrm{e}^{-N\phi(\zeta)}P_{12}^\zeta\right)^*.
\end{align}
Plugging the above four identities into \eqref{somebody}, we have
\begin{equation}\begin{split}\label{nobody 6}
  \frac{\uppercase\expandafter{\romannumeral1}_n}{\wh{Q}}-\frac{\uppercase\expandafter{\romannumeral2}_n}{\wh{Q}}&=\left(\mathrm{e}^{-\mathrm{i}\frac{16}{3}\xi^3(\beta)}\mathrm{e}^{-N\phi(z)}\right)\left(\mathrm{e}^{-\mathrm{i}\frac{16}{3}\xi^3(\beta)}\mathrm{e}^{-N\phi(\zeta)}\right)^*\\
  &\qquad \times \left(-\mathcal{C}_1P_{12}^z(P_{22}^{\zeta})^*-\mathcal{C}_2P_{12}^z(P_{12}^{\zeta})^*-\mathcal{C}_3P_{22}^z(P_{22}^{\zeta})^*+\mathcal{C}_4P_{22}^z(P_{12}^{\zeta})^*\right).
\end{split}
\end{equation}
By the definition of $P_{ij}$ in \eqref{Pij}, we have
\begin{align}
P_{12}^z(P_{22}^{\zeta})^*&=\left(\frac{q(\hat{s})}{2r_1N^{1/3}(z-b_c^*)}+\OO\Big(\frac{1}{N^{2/3}}\Big)\right)\left(1+\OO\Big(\frac{1}{N^{1/3}}\Big)\right)^*=\OO\Big(\frac{1}{N^{1/3}}\Big),\\
P_{12}^z(P_{12}^{\zeta})^*&=\left(\frac{q(\hat{s})}{2r_1N^{1/3}(z-b_c^*)}+\OO\Big(\frac{1}{N^{2/3}}\Big)\right)\left(\frac{q(\hat{s})}{2r_1N^{1/3}(\zeta-b_c^*)}+\OO\Big(\frac{1}{N^{2/3}}\Big)\right)^*=\OO\Big(\frac{1}{N^{2/3}}\Big),\\
P_{22}^z(P_{22}^{\zeta})^*&=\left(1+\OO\Big(\frac{1}{N^{1/3}}\Big)\right)\left(1+\OO\Big(\frac{1}{N^{1/3}}\Big)\right)^*=1+\OO\Big(\frac{1}{N^{1/3}}\Big),\\
P_{22}^z(P_{12}^{\zeta})^*&=\left(1+\OO\Big(\frac{1}{N^{1/3}}\Big)\right)\left(\frac{q(\hat{s})}{2r_1N^{1/3}(\zeta-b_c^*)}+\OO\Big(\frac{1}{N^{2/3}}\Big)\right)^*=\OO\Big(\frac{1}{N^{1/3}}\Big).
\end{align}
Using the above four identities and \eqref{C asymptotics} in \eqref{nobody 6}, we have
\begin{equation}\begin{split}\label{nobody 7}
   \frac{\uppercase\expandafter{\romannumeral1}_n}{\wh{Q}}-\frac{\uppercase\expandafter{\romannumeral2}_n}{\wh{Q}}&=\left(\mathrm{e}^{-\mathrm{i}\frac{16}{3}\xi^3(\beta)}\mathrm{e}^{-N\phi(z)}\right)\left(\mathrm{e}^{-\mathrm{i}\frac{16}{3}\xi^3(\beta)}\mathrm{e}^{-N\phi(\zeta)}\right)^*\\
  &  \qquad\times \Bigg(\OO\big(N^{1/3}\big) +\OO\big(N^{1/3}\big)
-\Big(\frac{Nb_c^2}{\bar{\zeta}}+\OO\big(N^{2/3}\big)\Big)\left(1+\OO\Big(\frac{1}{N^{1/3}}\Big)\right)+\OO\big(N^{1/3}\big)\Bigg).
\end{split}\end{equation}
This leads to
\begin{equation}\label{nobody 8}
  \frac{\uppercase\expandafter{\romannumeral1}_n}{\wh{Q}}-\frac{\uppercase\expandafter{\romannumeral2}_n}{\wh{Q}}=\left(\mathrm{e}^{-\mathrm{i}\frac{16}{3}\xi^3(\beta)}\mathrm{e}^{-N\phi(z)}\right)\left(\mathrm{e}^{-\mathrm{i}\frac{16}{3}\xi^3(\beta)}\mathrm{e}^{-N\phi(\zeta)}\right)^*\Big(-\frac{Nb_c^2}{\bar{\zeta}} +\OO\big(N^{2/3}\big)\Big).
\end{equation}
Multiplying \eqref{nobody 9} and \eqref{nobody 8}, we obtain
\begin{equation}\begin{split}\label{nobody 10}
  \uppercase\expandafter{\romannumeral1}_n-\uppercase\expandafter{\romannumeral2}_n=&\ -\mathrm{e}^{-Nz\bar{\zeta}}\Big(\frac{\mathrm{e}}{c+t}\Big)^{N(c+t)}\frac{1}{c+t}\sqrt{\frac{N(c+t)}{2\pi}}(z-a)^{Nc}\mathrm{e}^{Naz}\mathrm{e}^{tN\ell}\mathrm{e}^{-N\phi(z)}\\
&\quad\times\Big((\zeta-a)^{Nc}\mathrm{e}^{Na\zeta}\mathrm{e}^{tN\ell}\mathrm{e}^{-N\phi(\zeta)}\Big)^*\Big(\frac{Nb_c^2}{\bar{\zeta}} +\OO\big(N^{2/3}\big)\Big).
\end{split}
\end{equation}
By the definition of $\phi$ in \eqref{phi}, we have
\begin{equation}\label{nobody 20}
  \mathrm{e}^{-N\phi(z)}=\mathrm{e}^{-Naz}\mathrm{e}^{-tN\ell}z^{N(c+t)}(z-a)^{-Nc}.
\end{equation}
Using this and \eqref{c+t and bc} in \eqref{nobody 10}, we have
\begin{equation}\label{derivative 1.1}\begin{split}
\overline{\partial}_{\zeta}\mathcal{K}_n(z,\zeta)=\uppercase\expandafter{\romannumeral1}+\uppercase\expandafter{\romannumeral2}=-\mathrm{e}^{-Nz\bar{\zeta}}\Big(\frac{\mathrm{e}}{c+t}\Big)^{N(c+t)}N^{3/2}\sqrt{\frac{c+t}{2\pi}}z^{N(c+t)}\bar{\zeta}^{N(c+t)-1}\Big(1 +\OO\big(N^{-1/3}\big)\Big).
\end{split}
\end{equation}
To integrate the above identity, we define $F_N$ so that
\begin{equation}\label{derivative 1.0}
\mathcal{K}_n (z,\zeta)=\mathrm{e}^{-Nz\overline{\zeta}}\Big(\frac{\mathrm{e}}{c+t}\Big)^{N(c+t)}\sqrt{\frac{N(c+t)}{2\pi}}\frac{1}{z\overline{\zeta}-c-t}(z\overline{\zeta})^{(c+t)N}+F_N.
\end{equation}
Taking the derivative in terms of $\bar{\zeta}$ of both sides, one can check that
\begin{equation}\label{derivative 1.2}
\overline{\partial}_{\zeta}\mathcal{K}_n(z,\zeta)=-\Big(\frac{\mathrm{e}}{c+t}\Big)^{N(c+t)}N^{3/2}\sqrt{\frac{c+t}{2\pi}}\mathrm{e}^{-Nz\bar{\zeta}}z^{N(c+t)}\bar{\zeta}^{N(c+t)-1}\Big(1+\OO\big(N^{-1}\big)\Big)+\bar{\partial}_{\zeta}F_N.
\end{equation}
Comparing \eqref{derivative 1.1} and \eqref{derivative 1.2}, we can see that
\begin{equation}\label{derivative 1.4}
\bar{\partial}_{\zeta}F_N=-\Big(\frac{\mathrm{e}}{c+t}\Big)^{N(c+t)}N^{3/2}\sqrt{\frac{c+t}{2\pi}}\mathrm{e}^{-Nz\bar{\zeta}}z^{N(c+t)}\bar{\zeta}^{N(c+t)-1}\Big(\OO\big(N^{-1/3}\big)+\OO\big(N^{-1}\big)\Big).
\end{equation}
Note that the first error $\OO(N^{-1/3})$ comes from \eqref{derivative 1.1}, and therefore it is irrelevant to $\zeta$. For the second error coming from \eqref{derivative 1.2}, it is uniform for $z\bar{\zeta}$ away from $b_c^2$. Thus, combining \eqref{derivative 1.0}, \eqref{derivative 1.2} and \eqref{derivative 1.4}, we have
\begin{equation} \label{derivative 1.5}
\mathcal{K}_n (z,\zeta)=\mathrm{e}^{-Nz\overline{\zeta}}\Big(\frac{\mathrm{e}}{c+t}\Big)^{N(c+t)}\sqrt{\frac{N(c+t)}{2\pi}}\frac{1}{z\overline{\zeta}-c-t}(z\overline{\zeta})^{(c+t)N}\left(1+\OO\big(N^{-1/3}\big)\right)+C_N,
\end{equation}
where $C_N$ is a constant of integration unrelated to $\zeta$. Given the symmetry between $z$ and $\zeta$ in the expression of the kernel, one can see that $C_N$ is also unrelated to $z$. 
By the relation between pre-kernel and kernel in \eqref{kernel and pre}, one can see that
\begin{equation}
{\bf K}_{n}(z,{z})={\mathcal K}_{n}(z,z).
    \end{equation}
    It is proved in \cite[Prop. 3.6]{MR2742007} that
    \begin{equation} \label{exponentially decay}
    {\bf K}_{n}(z,{z})\leq MN\mathrm{e}^{-N\mathcal{U}_{2D}(z)}, \qquad z\in \partial S \cup S^c.
    \end{equation}
  Here, $M$ is a constant and
    \begin{equation}\label{U2D}
    \mathcal{U}_{2D}(z):=Q(z)-\frac{2 t}{\mathrm{Area}(S)}\int_{S}\log |z-w|\mathrm{d}A(w)+l_{2D},
    \end{equation}
    where $\mathrm{Area}(S)$ is the standard area measure of the droplet $S$ and $l_{2D}$ is a constant chosen so that $\mathcal{U}_{2D}(z)=0$, for all $z\in S$. If we let $z=\zeta\rightarrow\infty$, one can see that $\mathcal{U}_{2D}(z)\rightarrow+\infty$, and thus  
    $\KK_n(z,z)={\bf K}_{n}(z,{z})$ exponentially decays by \eqref{exponentially decay}. In addition, one can check that, at this time, the first term in \eqref{derivative 1.5} is also exponentially suppressed.  Integrating the above analyses, we can draw the conclusion that
    \begin{equation}
        C_N\equiv 0.
    \end{equation}
    Therefore, we have
    \begin{equation} 
\mathcal{K}_n (z,\zeta)=\mathrm{e}^{-Nz\overline{\zeta}}\Big(\frac{\mathrm{e}}{c+t}\Big)^{N(c+t)}\sqrt{\frac{N(c+t)}{2\pi}}\frac{1}{z\overline{\zeta}-c-t}(z\overline{\zeta})^{(c+t)N}\left(1+\OO\big(N^{-1/3}\big)\right).
\end{equation}
By \eqref{kernel and pre}, we have
\begin{equation}\begin{split}
{\bf K}_{n}(z,{\zeta})
&=\sqrt{\frac{N(c+t)}{2\pi}}\frac{1}{z\overline{\zeta}-c-t}\frac{|z-a|^{Nc}|\zeta-a|^{Nc}}{(z-a)^{Nc}(\overline\zeta-a)^{Nc}}(z\overline{\zeta})^{(c+t)N}\Big(\frac{1}{c+t}\Big)^{N(c+t)}\\
&\qquad \times 
\mathrm{e}^{N(c+t)-\frac{N}{2}|z|^2-\frac{N}{2}|\zeta|^2}\Big(1+\mathcal{O}\big(N^{-1/3}\big)\Big).
\end{split}
\end{equation}
This ends the proof of the exterior case.
\end{proof}

\subsubsection{Proof of the interior case}\label{Proof of the inside case}
\begin{proof}
  Similarly, we can calculate the interior case where both $z,\zeta \in \Int (\mathcal{B})$. Substituting the asymptotics of orthogonal polynomials in \eqref{simple OP inside}, we have
  \begin{align}
\frac{q_n(z)}{\mathrm{e}^{Naz}}\Big(\frac{p_n(\zeta)}{\mathrm{e}^{Na\zeta}\mathrm{e}^{-\mathrm{i}\frac{16}{3}\xi^3(\beta)}\mathrm{e}^{tN\ell}}\Big)^*&=-P_{11}^z\big(P_{21}^{\zeta}\big)^*,\\
\frac{q_n(z)}{\mathrm{e}^{Naz}}\Big(\frac{q_n(\zeta)}{\mathrm{e}^{Na\zeta}}\Big)^*&=P_{11}^z\big(P_{11}^{\zeta}\big)^*,\\
\frac{p_n(z)}{\mathrm{e}^{Naz}\mathrm{e}^{\mathrm{i}\frac{16}{3}\xi^3(\beta)}\mathrm{e}^{tN\ell}}\Big(\frac{p_n(\zeta)}{\mathrm{e}^{Na\zeta}\mathrm{e}^{\mathrm{i}\frac{16}{3}\xi(\beta)^3}\mathrm{e}^{tN\ell}}\Big)^*&=P_{21}^z\big(P_{21}^{\zeta}\big)^*,\\
\frac{p_n(z)}{\mathrm{e}^{Naz}\mathrm{e}^{\mathrm{i}\frac{16}{3}\xi^3(\beta)}\mathrm{e}^{tN\ell}}\Big(\frac{q_n(\zeta)}{\mathrm{e}^{Na\zeta}}\Big)^*&=-P_{21}^z\big(P_{11}^{\zeta}\big)^*.
\end{align}
Substituting the above four identities into \eqref{somebody}, we have
\begin{equation}\label{nobody 11}
    \frac{\uppercase\expandafter{\romannumeral1}_n}{\wh{Q}}-\frac{\uppercase\expandafter{\romannumeral2}_n}{\wh{Q}}=\mathcal{C}_1P_{11}^z(P_{21}^{\zeta})^*-\mathcal{C}_2P_{11}^z(P_{11}^{\zeta})^*-\mathcal{C}_3P_{21}^z(P_{21}^{\zeta})^*-\mathcal{C}_4P_{21}^z(P_{11}^{\zeta})^*.
\end{equation}
By the definition of $P_{ij}$ in \eqref{Pij}, we have
\begin{align}
  P_{11}^z(P_{21}^{\zeta})^*&=\Big(1+\OO\big(N^{-1/3}\big)\Big)\Big(\frac{q(\hat{s})}{2r_1N^{1/3}(\zeta-b_c^*)}+\OO\big(N^{-2/3}\big)\Big)^*=\OO\big(N^{-1/3}\big),\\
  P_{11}^z(P_{11}^{\zeta})^*&=\Big(1+\OO\big(N^{-1/3}\big)\Big)\Big(1+\OO\big(N^{-1/3}\big)\Big)^*=1+\OO\big(N^{-1/3}\big),\\
  P_{21}^z(P_{21}^{\zeta})^*&=\Big(\frac{q(\hat{s})}{2r_1N^{1/3}(z-b_c^*)}+\OO\big(N^{-2/3}\big)\Big)\Big(\frac{q(\hat{s})}{2r_1N^{1/3}(\zeta-b_c^*)}+\OO\big(N^{-2/3}\big)\Big)^*=\OO\big(N^{-2/3}\big),\\
  P_{21}^z(P_{11}^{\zeta})^*&=\Big(\frac{q(\hat{s})}{2r_1N^{1/3}(z-b_c^*)}+\OO\big(N^{-2/3}\big)\Big)\Big(1+\OO\big(N^{-1/3}\big)\Big)^*=\OO\big(N^{-1/3}\big).
\end{align}
Plugging the above four identities and \eqref{C asymptotics} into \eqref{nobody 11}, we have
\begin{equation}\begin{split}\label{nobody 12}
  \frac{\uppercase\expandafter{\romannumeral1}_n}{\wh{Q}}-\frac{\uppercase\expandafter{\romannumeral2}_n}{\wh{Q}}&=\OO\big(N^{1/3}\big)-\Big(-\frac{Nb_c\sqrt{c}}{\bar{\zeta}-a}+\OO\big(N^{2/3}\big)\Big)\left(1+\OO\big(N^{-1/3}\big)\right)+\OO\big(N^{1/3}\big)+\OO\big(N^{1/3}\big)\\
  &=\frac{Nb_c\sqrt{c}}{\bar{\zeta}-a}+\OO\big(N^{2/3}\big).
\end{split}\end{equation}
Multiplying \eqref{nobody 9} and \eqref{nobody 12}, we obtain
\begin{equation}\begin{split} 
\uppercase\expandafter{\romannumeral1}_n-\uppercase\expandafter{\romannumeral2}_n=\Big(\frac{\uppercase\expandafter{\romannumeral1}_n}{\wh{Q}}-\frac{\uppercase\expandafter{\romannumeral2}_n}{\wh{Q}}\Big)\times
\wh{Q}&=\mathrm{e}^{-Nz\bar{\zeta}}\Big(\frac{\mathrm{e}}{c+t}\Big)^{N(c+t)}N^{3/2}\sqrt{\frac{c}{2\pi}}(z-a)^{Nc}\mathrm{e}^{Naz}\mathrm{e}^{\mathrm{i}\frac{16}{3}\xi(\beta)^3}\mathrm{e}^{tN\ell}\\
&\qquad\times\Big((\zeta-a)^{Nc-1}\mathrm{e}^{Na\zeta}\mathrm{e}^{\mathrm{i}\frac{16}{3}\xi(\beta)^3}\mathrm{e}^{tN\ell}\Big)^*\Big(1+\mathcal{O}\big(N^{-1/3}\big)\Big).
\end{split}
\end{equation}
The left-hand side is exactly the derivative of the pre-kernel according to \eqref{division for CDI}, i.e.,
\begin{equation}\begin{split}
  \overline{\partial}_{\zeta}\mathcal{K}_n(z,\zeta)=&\ 
  \mathrm{e}^{-Nz\bar{\zeta}}\Big(\frac{\mathrm{e}}{c+t}\Big)^{N(c+t)}N^{3/2}\sqrt{\frac{c}{2\pi}}(z-a)^{Nc}\mathrm{e}^{Naz}\mathrm{e}^{\mathrm{i}\frac{16}{3}\xi(\beta)^3}\mathrm{e}^{tN\ell}\\
&\qquad\times\Big((\zeta-a)^{Nc-1}\mathrm{e}^{Na\zeta}\mathrm{e}^{\mathrm{i}\frac{16}{3}\xi(\beta)^3}\mathrm{e}^{tN\ell}\Big)^*\Big(1+\mathcal{O}\big(N^{-1/3}\big)\Big).
\end{split}\end{equation}
By integrating the above identity - following a derivation similar to that in the proof of the exterior case (see Section \ref{sec:proof of the outside case}), except that we let $z=\zeta\rightarrow a$ instead of $\infty$ to show that the constant of integration vanishes, we have
\begin{equation}\begin{split}
\mathcal{K}_n(z,\zeta)=&\ 
  \mathrm{e}^{-Nz\bar{\zeta}}\Big(\frac{\mathrm{e}}{c+t}\Big)^{N(c+t)}\sqrt{\frac{Nc}{2\pi}}
  \frac{1}{c-(z-a)(\bar{\zeta}-a)}(z-a)^{Nc}\mathrm{e}^{Naz}\mathrm{e}^{\mathrm{i}\frac{16}{3}\xi(\beta)^3}\mathrm{e}^{tN\ell}\\
&\qquad\times\Big((\zeta-a)^{Nc}\mathrm{e}^{Na\zeta}\mathrm{e}^{\mathrm{i}\frac{16}{3}\xi(\beta)^3}\mathrm{e}^{tN\ell}\Big)^*\Big(1+\mathcal{O}\big(N^{-1/3}\big)\Big).
\end{split}\end{equation}
By the relation between pre-kernel and kernel in \eqref{kernel and pre}, we obtain
    \begin{equation}\begin{split}
{\bf K}_{n}(z,{\zeta})&=\sqrt{\frac{Nc}{2\pi}}
  \frac{|z-a|^{Nc}|\zeta-a|^{Nc}}{c-(z-a)(\bar{\zeta}-a)}\Big(\frac{1}{c+t}\Big)^{N(c+t)}\mathrm{e}^{N(c+t)-\frac{N}{2}|z|^2-\frac{N}{2}|\zeta|^2} \\
  &\qquad\times\mathrm{e}^{Naz}\mathrm{e}^{\mathrm{i}\frac{16}{3}\xi(\beta)^3}\mathrm{e}^{tN\ell}\Big(\mathrm{e}^{Na\zeta}\mathrm{e}^{\mathrm{i}\frac{16}{3}\xi(\beta)^3}\mathrm{e}^{tN\ell}\Big)^*\Big(1+\mathcal{O}\big(N^{-1/3}\big)\Big).
\end{split}
    \end{equation}
This ends the proof of the interior case.
\end{proof}
Combining Sections \ref{sec:proof of the outside case} and \ref{Proof of the inside case}, we complete the proof of Theorem \ref{Thm_case 12}.

\subsection{Proof of Theorem \ref{Thm_case 3}}\label{sec:proof of case 3}
For convenience, We first write
  \begin{equation}\label{u}
    z=b_c+u, \qquad \frac 1u=\OO\big(N^{\tau}\big),
  \end{equation}
  where $0\leq \tau<1/3$.
  By the relation between $b_c$ and $b_c^*$ in \eqref{b_c^*}, we have
  \begin{equation}\label{1/(z-b_c^*)}
\frac{1}{z-b_c^*}=\frac{1}{u}+\mathcal{O}\Big(\frac{N^{2 \tau}}{N^{2 / 3}}\Big) .
\end{equation}
By the above identity, the definition of $P_{ij}$ in \eqref{Pij}, and the expansion of $r_1$ in \eqref{r1 r2 r3}, we have
\begin{equation}\label{capital P z 2}
  \begin{split}
 P_{11}^z=1+\frac{\gamma_c r(\hat{s})}{2 u N^{1 / 3}}+\mathcal{O}\Big(\frac{N^{2 \tau}}{N^{2/3}}\Big), \quad
 P_{22}^z=1-\frac{\gamma_c r(\hat{s})}{2 u N^{1 / 3}}+\mathcal{O}\Big(\frac{N^{2 \tau}}{N^{2/3}}\Big),
\end{split}
\end{equation}
and 
\begin{equation}\label{capital P z 1}
  \begin{split}
P_{12}^z=-\frac{\gamma_c q(\hat{s})}{2 u N^{1 / 3}}+\mathcal{O}\Big(\frac{N^{2\tau}}{N^{2/3}}\Big), \quad P_{21}^z=-\frac{\gamma_c q(\hat{s})}{2 u N^{1 / 3}}+\mathcal{O}\Big(\frac{N^{2 \tau}}{N^{2/3}}\Big).
   \end{split}
\end{equation}
Similarly, for $\zeta$ away from the merging point, we have
\begin{equation}\label{capital P zeta}
  \begin{split}
P_{12}^{\zeta}=&-\frac{\gamma_cq(\hat{s})}{2 N^{1 / 3}\left(\zeta-b_c^*\right)}
+\mathcal{O}\Big(\frac{1}{N^{2/3}}\Big),\\
P_{22}^{\zeta}=&1-\frac{\gamma_cr(\hat{s})}{2N^{1/3}(\zeta-b_c^*)}+\OO\Big(\frac{1}{N^{}}\Big).
  \end{split}
\end{equation}
Below we can begin the proof.
\begin{proof}
  Similar to the proof of Theorem \ref{Thm_case 12}, we start from substituting the asymptotics of orthogonal polynomials in \eqref{simple OP outside} and \eqref{simple OP Dc} into \eqref{somebody}. 
  Note that now both $z$ and $\zeta$ are in the exterior of $\BB$ with $\zeta$ away from $b_c$ while $z\in D_c\backslash D_{\tau}$, i.e., $z\in \Ext(\mathcal{B})\cap (D_c\backslash D_{\tau})$ and $\zeta\in  \Ext{\BB}\backslash D_c$. Thus, we need to use \eqref{simple OP Dc} to express the asymptotics of orthogonal polynomials at $z$ and \eqref{simple OP outside} at $\zeta$.
  By \eqref{simple OP outside} and \eqref{simple OP Dc}, we have
    \begin{align}
\frac{q_n(z)}{\mathrm{e}^{Naz}}\Big(\frac{p_n(\zeta)}{\mathrm{e}^{Na\zeta}\mathrm{e}^{-\mathrm{i}\frac{16}{3}\xi^3(\beta)}\mathrm{e}^{tN\ell}}\Big)^*&=\Big(-P_{11}^z+\mathrm{e}^{-\mathrm{i} \frac{16}{3} \xi(\beta)^3} \mathrm{e}^{-N \phi(z)} P_{12}^z\Big)\Big(\mathrm{e}^{-\mathrm{i}\frac{16}{3}\xi^3(\beta)}\mathrm{e}^{-N\phi(\zeta)}P_{22}^{\zeta}\Big)^*,\\
\frac{q_n(z)}{\mathrm{e}^{Naz}}\Big(\frac{q_n(\zeta)}{\mathrm{e}^{Na\zeta}}\Big)^*&=\Big(-P_{11}^z+\mathrm{e}^{-\mathrm{i} \frac{16}{3} \xi(\beta)^3} \mathrm{e}^{-N \phi(z)} P_{12}^z\Big)\Big(\mathrm{e}^{-\mathrm{i} \frac{16}{3} \xi(\beta)^3} \mathrm{e}^{-N \phi(\zeta)} P_{12}^{\zeta}\Big)^*,\\
\frac{p_n(z)}{\mathrm{e}^{Naz}\mathrm{e}^{\mathrm{i}\frac{16}{3}\xi^3(\beta)}\mathrm{e}^{tN\ell}}\Big(\frac{p_n(\zeta)}{\mathrm{e}^{Na\zeta}\mathrm{e}^{\mathrm{i}\frac{16}{3}\xi(\beta)^3}\mathrm{e}^{tN\ell}}\Big)^*&=\Big(P_{21}^z+\mathrm{e}^{-\mathrm{i}\frac{16}{3}\xi^3(\beta)}\mathrm{e}^{-N\phi(z)}P_{22}^z\Big)\Big(\mathrm{e}^{-\mathrm{i}\frac{16}{3}\xi^3(\beta)}\mathrm{e}^{-N\phi(\zeta)}P_{22}^{\zeta}\Big)^*,\\
\frac{p_n(z)}{\mathrm{e}^{Naz}\mathrm{e}^{\mathrm{i}\frac{16}{3}\xi^3(\beta)}\mathrm{e}^{tN\ell}}\Big(\frac{q_n(\zeta)}{\mathrm{e}^{Na\zeta}}\Big)^*&=\Big(P_{21}^z+\mathrm{e}^{-\mathrm{i}\frac{16}{3}\xi^3(\beta)}\mathrm{e}^{-N\phi(z)}P_{22}^z\Big)\Big(\mathrm{e}^{-\mathrm{i} \frac{16}{3} \xi(\beta)^3} \mathrm{e}^{-N \phi(\zeta)} P_{12}^{\zeta}\Big)^*.
\end{align}
Plugging the above four identities into \eqref{somebody}, we have
  \begin{align}\label{5.8}
\frac{\uppercase\expandafter{\romannumeral1}_n}{\wh{Q}}-\frac{\uppercase\expandafter{\romannumeral2}_n}{\wh{Q}}= &\ - \mathcal{C}_1\left(-P_{11}^z+\mathrm{e}^{-\mathrm{i} \frac{16}{3} \xi(\beta)^3} \mathrm{e}^{-N \phi(z)} P_{12}^z\right)\left(\mathrm{e}^{-\mathrm{i} \frac{16}{3} \xi(\beta)^3} \mathrm{e}^{-N \phi(\zeta)} P_{22}^\zeta\right)^* \\
& -\mathcal{C}_2\left(-P_{11}^z+\mathrm{e}^{-\mathrm{i} \frac{16}{3} \xi(\beta)^3} \mathrm{e}^{-N \phi(z)} P_{12}^z\right)\left(\mathrm{e}^{-\mathrm{i} \frac{16}{3} \xi(\beta)^3} \mathrm{e}^{-N \phi(\zeta)} P_{12}^\zeta\right)^* \\
& -\mathcal{C}_3\left(P_{21}^z+\mathrm{e}^{-\mathrm{i} \frac{16}{3} \xi(\beta)^3} \mathrm{e}^{-N \phi(z)} P_{22}^z\right)\left(\mathrm{e}^{-\mathrm{i} \frac{16}{3} \xi(\beta)^3} \mathrm{e}^{-N \phi(\zeta)} P_{22}^\zeta\right)^* \\
& +\mathcal{C}_4\left(P_{21}^z+\mathrm{e}^{-\mathrm{i} \frac{16}{3} \xi(\beta)^3} \mathrm{e}^{-N \phi(z)} P_{22}^z\right)\left(\mathrm{e}^{-\mathrm{i} \frac{16}{3} \xi(\beta)^3} \mathrm{e}^{-N \phi(\zeta)} P_{12}^\zeta\right)^*.
\end{align}
Simplifying the above identity, we have
\begin{equation}
  \label{remaining parts}
\begin{split} 
&\frac{\uppercase\expandafter{\romannumeral1}_n}{\wh{Q}}-\frac{\uppercase\expandafter{\romannumeral2}_n}{\wh{Q}} \\
=&\ \left(\mathrm{e}^{-\mathrm{i} \frac{16}{3} \xi(\beta)^3} \mathrm{e}^{-N \phi(\zeta)}\right)^*\left(\mathcal{C}_1 P_{11}^z\left(P_{22}^\zeta\right)^*+\mathcal{C}_2 P_{11}^z\left(P_{12}^\zeta\right)^*-\mathcal{C}_3 P_{21}^z\left(P_{22}^\zeta\right)^*+\mathcal{C}_4 P_{21}^z\left(P_{12}^\zeta\right)^*\right) \\
&\qquad +\mathrm{e}^{-\mathrm{i} \frac{16}{3} \xi(\beta)^3} \mathrm{e}^{-N \phi(z)}\left(\mathrm{e}^{-\mathrm{i} \frac{16}{3} \xi(\beta)^3} \mathrm{e}^{-N \phi(\zeta)}\right)^*\\
&\qquad \times \left(-\mathcal{C}_1 P_{12}^z\left(P_{22}^\zeta\right)^*-\mathcal{C}_2 P_{12}^z\left(P_{12}^\zeta\right)^*-\mathcal{C}_3 P_{22}^z\left(P_{22}^\zeta\right)^*+\mathcal{C}_4 P_{22}^z\left(P_{12}^\zeta\right)^*\right).
\end{split}
\end{equation}
Using \eqref{capital P z 2} and \eqref{capital P z 1} for $P_{ij}^{z}$, \eqref{capital P zeta} for $P_{ij}^{\zeta}$, we have
\begin{align}
P_{11}^z(P_{22}^{\zeta})^*&=\left(1+\OO\Big(\frac{N^{\tau}}{N^{1/3}}\Big)\right)\left(1+\OO\big(N^{-1/3}\big)\right)^*=\OO(1),\\
P_{11}^z(P_{12}^{\zeta})^*&=\left(1+\OO\Big(\frac{N^{\tau}}{N^{1/3}}\Big)\right)\left(-\frac{\gamma_cq(\hat{s})}{2N^{1/3}(\zeta-b_c^*)}+\OO\Big(\frac{1}{N^{2/3}}\Big)\right)^*=\OO\Big(\frac{1}{N^{1/3}}\Big),\\
P_{21}^z(P_{22}^{\zeta})^*&=\left(-\frac{\gamma_cq(\hat{s})}{2uN^{1/3}}+\OO\Big(\frac{N^{2\tau}}{N^{2/3}}\Big)\right)\left(1+\OO\Big(\frac{1}{N^{1/3}}\Big)\right)^*
=-\frac{\gamma_cq(\hat{s})}{2uN^{1/3}}+\OO\Big(\frac{N^{2\tau}}{N^{2/3}}\Big),\\
P_{21}^z(P_{12}^{\zeta})^*&=\left(-\frac{\gamma_cq(\hat{s})}{2uN^{1/3}}+\OO\Big(\frac{N^{2\tau}}{N^{2/3}}\Big)\right)\left(-\frac{\gamma_cq(\hat{s})}{2N^{1/3}(\zeta-b_c^*)}+\OO\Big(\frac{1}{N^{2/3}}\Big)\right)^*=\OO\Big(\frac{N^{\tau}}{N^{2/3}}\Big).
\end{align}
By the above four identities and \eqref{C asymptotics}, we have
\begin{equation}\label{expansions for CP 1}
  \begin{split}
&\mathcal{C}_1 P_{11}^z\left(P_{22}^\zeta\right)^*+\mathcal{C}_2 P_{11}^z\left(P_{12}^\zeta\right)^*-\mathcal{C}_3 P_{21}^z\left(P_{22}^\zeta\right)^*+\mathcal{C}_4 P_{21}^z\left(P_{12}^\zeta\right)^*\\
&=  \OO(N^{2/3})+\OO(N^{2/3})
-\Big(\frac{Nb_c^2}{\bar{\zeta}}+\OO\big(N^{2/3}\big)\Big)
\left(-\frac{\gamma_c q(\hat{s})}{2 u N^{1 / 3}}+\mathcal{O}\left(\frac{N^{2 \tau}}{N^{2/3}}\right)\right)
+\OO\left({N^{\tau}}\right)\\
&= \frac{\gamma_cq(\hat{s})b_c^2N^{2/3}}{2\bar{\zeta}u}+\OO\big(N^{2/3}, N^{1/3+2\tau}\big),
  \end{split}
\end{equation}
where the two error terms in the last line can be originated as $\OO(N^{2/3})$ comes from $\mathcal{C}_1 P_{11}^z\left(P_{22}^\zeta\right)^*$ and $\mathcal{C}_2 P_{11}^z\left(P_{12}^\zeta\right)^*$,  $\OO(N^{1/3+2\tau})$ comes from $\mathcal{C}_3 P_{21}^z\left(P_{22}^\zeta\right)^*$. In addition, the remaining $\mathcal{C}_4 P_{21}^z\left(P_{12}^\zeta\right)^*$ is $\OO(N^{\tau})$, which is not comparable to other errors. Note that $2/3+\tau>\mathrm{max}(2/3, 1/3+2\tau)$ for $0<\tau<1/3$. This reveals that the leading  term does not vanish for all $0<\tau<1/3$. Similarly,using \eqref{capital P z 2} and \eqref{capital P z 1} for $P_{ij}^{z}$, \eqref{capital P zeta} for $P_{ij}^{\zeta}$, we have
\begin{align}
P_{12}^z(P_{22}^{\zeta})^*&=\left(-\frac{\gamma_c q(\hat{s})}{2 u N^{1 / 3}}+\mathcal{O}\Big(\frac{1}{u^2 N^{2/3}}\Big)\right)\left(1+\OO\Big(\frac{1}{N^{1/3}}\Big)\right)=\OO\Big(\frac{N^{\tau}}{N^{1/3}}\Big),\\
P_{12}^z(P_{12}^{\zeta})^*&=\left(-\frac{\gamma_cq(\hat{s})}{2uN^{1/3}}+\OO\Big(\frac{1}{u^2N^{2/3}}\Big)\right)\cdot \OO\Big(\frac{1}{N^{1/3}}\Big)=\OO\Big(\frac{N^{\tau}}{N^{2/3}}\Big),\\
P_{22}^z(P_{22}^{\zeta})^*&=\left(1-\frac{\gamma_c r(\hat{s})}{2 u N^{1 / 3}}+\mathcal{O}\left(\frac{N^{2 \tau}}{N^{2/3}}\right)\right)\left(1+\OO\Big(\frac{1}{N^{1/3}}\Big)\right)^*
=1
+\mathcal{O}\left(\frac{N^{ \tau}}{N^{1/3}}\right),\\
P_{22}^z(P_{12}^{\zeta})^*&=\left(1+\OO\Big(\frac{1}{uN^{1/3}}\Big)\right)\cdot \OO\Big(\frac{1}{N^{1/3}}\Big)=\OO\big(N^{-1/3}\big).
\end{align}
By the above four identities and \eqref{C asymptotics}, we have
\begin{equation} \label{expansions for CP 2}
  \begin{split}
&-\mathcal{C}_1 P_{12}^z\left(P_{22}^\zeta\right)^*-\mathcal{C}_2 P_{12}^z\left(P_{12}^\zeta\right)^*-\mathcal{C}_3 P_{22}^z\left(P_{22}^\zeta\right)^*+\mathcal{C}_4 P_{22}^z\left(P_{12}^\zeta\right)^*\\
&= \OO\big(N^{1/3+\tau}\big)
+\OO\big(N^{1/3+\tau}\big)- \left(\frac{N b_c^2}{\bar{\zeta}}+\mathcal{O}\big(N^{2 / 3}\big)\right)\left(1
+\mathcal{O}\left(\frac{N^{\tau}}{N^{1/3}}\right)\right)
 +\OO\big(N^{1/3}\big)\\
&= -\frac{Nb_c^2}{\bar{\zeta}}+\OO\big(N^{2/3+\tau}\big),
  \end{split}
\end{equation}
It is easy to see that the first term in the last line does not vanish for all $0<\tau<1/3$.
Plugging \eqref{expansions for CP 1} and \eqref{expansions for CP 2} into \eqref{remaining parts}, we have
\begin{equation}
\begin{split} 
\frac{\uppercase\expandafter{\romannumeral1}_n}{\wh{Q}}-\frac{\uppercase\expandafter{\romannumeral2}_n}{\wh{Q}} 
=&\ \left(\mathrm{e}^{-\mathrm{i} \frac{16}{3} \xi(\beta)^3} \mathrm{e}^{-N \phi(\zeta)}\right)^*\left(\frac{\gamma_cqb_c^2N^{2/3}}{2\bar{\zeta}u}+\OO\big(N^{2/3}, N^{1/3+2\tau}\big)\right) \\
&\qquad +\mathrm{e}^{-\mathrm{i} \frac{16}{3} \xi(\beta)^3} \mathrm{e}^{-N \phi(z)}\left(\mathrm{e}^{-\mathrm{i} \frac{16}{3} \xi(\beta)^3} \mathrm{e}^{-N \phi(\zeta)}\right)^* \left(-\frac{Nb_c^2}{\bar{\zeta}}+\OO\left(N^{2/3+\tau}\right)\right).
\end{split}
\end{equation}
Multiplying the above result with $\wh{Q}$ in \eqref{nobody 9}, we arrive at the expansion of $\uppercase\expandafter{\romannumeral1}_n-\uppercase\expandafter{\romannumeral2}_n$ as 
\begin{equation}\label{nobody 21}
\begin{split}
\uppercase\expandafter{\romannumeral1}_n-\uppercase\expandafter{\romannumeral2}_n&=\wh{Q}\times\Big(\frac{\uppercase\expandafter{\romannumeral1}_n}{\wh{Q}}-\frac{\uppercase\expandafter{\romannumeral2}_n}{\wh{Q}}\Big)\\
&=\mathrm{e}^{-Nz\bar{\zeta}}\Big(\frac{\mathrm{e}}{c+t}\Big)^{N(c+t)}\frac{1}{c+t}\sqrt{\frac{N(c+t)}{2\pi}}(z-a)^{Nc}\mathrm{e}^{Naz}\mathrm{e}^{\mathrm{i}\frac{16}{3}\xi(\beta)^3}\mathrm{e}^{tN\ell}\\
&\qquad\times\Big((\zeta-a)^{Nc}\mathrm{e}^{Na\zeta}\mathrm{e}^{\mathrm{i}\frac{16}{3}\xi(\beta)^3}\mathrm{e}^{tN\ell}\Big)^*\Big(1+\mathcal{O}\big(N^{-1}\big)\Big)\\
&\qquad \times\Bigg[\left(\mathrm{e}^{-\mathrm{i} \frac{16}{3} \xi(\beta)^3} \mathrm{e}^{-N \phi(\zeta)}\right)^*\left(\frac{\gamma_cqb_c^2N^{2/3}}{2\bar{\zeta}u}+\OO\big(N^{2/3}, N^{1/3+2\tau}\big)\right) \\
&\qquad +\mathrm{e}^{-\mathrm{i} \frac{16}{3} \xi(\beta)^3} \mathrm{e}^{-N \phi(z)}\left(\mathrm{e}^{-\mathrm{i} \frac{16}{3} \xi(\beta)^3} \mathrm{e}^{-N \phi(\zeta)}\right)^* \left(-\frac{Nb_c^2}{\bar{\zeta}}+\OO\left(N^{2/3+\tau}\right)\right)\Bigg].
\end{split}\end{equation}
In order to simplify the exponential terms, 
by \eqref{nobody 20}, we substitute $\mathrm{e}^{-N\phi}$ terms and have
\begin{align}\label{nobody 27}
  (z-a)^{Nc}\mathrm{e}^{Naz}\mathrm{e}^{\mathrm{i}\frac{16}{3}\xi(\beta)^3}\mathrm{e}^{tN\ell}\mathrm{e}^{-\mathrm{i} \frac{16}{3} \xi(\beta)^3} \mathrm{e}^{-N \phi(z)}=z^{N(c+t)},
\end{align}
and one can replace $z$ with $\zeta$ in the above identity. Thus, by this and \eqref{division for CDI}we further simplify \eqref{nobody 21} as
\begin{equation}\label{nobody 1004}
\begin{split}
\overline{\partial}_{\zeta}\mathcal{K}_n(z,\zeta) &=
\uppercase\expandafter{\romannumeral1}_n-\uppercase\expandafter{\romannumeral2}_n=\wh{Q}\times\Big(\frac{\uppercase\expandafter{\romannumeral1}_n}{\wh{Q}}-\frac{\uppercase\expandafter{\romannumeral2}_n}{\wh{Q}}\Big)\\
&=\mathrm{e}^{-Nz\bar{\zeta}}\Big(\frac{\mathrm{e}}{c+t}\Big)^{N(c+t)}N^{3/2}\sqrt{\frac{c+t}{2\pi}}z^{N(c+t)}\bar{\zeta}^{N(c+t)-1}\Big(1+\mathcal{O}\big(N^{-2/3}\big)\Big)\\
&\qquad \times\Bigg[\mathrm{e}^{\mathrm{i} \frac{16}{3} \xi(\beta)^3} \mathrm{e}^{N \phi(z)}\left(\frac{\gamma_cq(\hat{s})}{2uN^{1/3}}+\OO\Big(\frac{1}{N^{1/3}},\frac{N^{2\tau}}{N^{2/3}}\Big)\right) 
 + \left(-1+\OO\Big(\frac{N^{\tau}}{N^{1/3}}\Big)\right)\Bigg].
\end{split}\end{equation}
Note that the above error terms are all irrelative to $\zeta$. We write 
\begin{equation}\begin{split}
\mathcal{K}_n(z,\zeta) 
&=\mathrm{e}^{-Nz\bar{\zeta}}\Big(\frac{\mathrm{e}}{c+t}\Big)^{N(c+t)}\sqrt{\frac{N(c+t)}{2\pi}}\frac{1}{z\bar{\zeta}-c-t}(z\bar{\zeta})^{N(c+t)}\\
&\qquad\qquad  \times\Big(-\mathrm{e}^{\mathrm{i} \frac{16}{3} \xi(\beta)^3} \mathrm{e}^{N \phi(z)}\frac{\gamma_cq(\hat{s})}{2uN^{1/3}} 
+ 1\Big)+F_N.
\end{split}\end{equation}
Taking the derivative of $\bar{\zeta}$ in the above identity, we have
\begin{equation}\begin{split}\label{integral 3.1}
\bar{\partial}_{\zeta}\mathcal{K}_n(z,\zeta) 
&=-\mathrm{e}^{Nz\bar{\zeta}}\Big(\frac{\mathrm{e}}{c+t}\Big)^{N(c+t)}N^{3/2}\sqrt{\frac{c+t}{2\pi}}z^{N(c+t)}\bar{\zeta}^{N(c+t)-1}\left(1+\OO\Big(\frac{1}{N}\Big)\right)\\
&\qquad\qquad  \times\Big(-\mathrm{e}^{\mathrm{i} \frac{16}{3} \xi(\beta)^3} \mathrm{e}^{N \phi(z)}\frac{\gamma_cq(\hat{s})}{2uN^{1/3}} 
+ 1\Big)+\bar{\partial}_{\zeta}F_N.
\end{split}\end{equation}
One can see that the error $\OO(N^{-1})$ is uniform for $\zeta$ in our case. Comparing \eqref{nobody 1004} and \eqref{integral 3.1}, one can check that
\begin{equation}
\begin{split}
\bar{\partial}_{\zeta}F_n=\mathrm{e}^{-Nz\bar{\zeta}}\Big(\frac{\mathrm{e}}{c+t}\Big)^{N(c+t)}N^{3/2}\sqrt{\frac{c+t}{2\pi}}z^{N(c+t)}\bar{\zeta}^{N(c+t)-1}\\
\times\left[\mathrm{e}^{\mathrm{i} \frac{16}{3} \xi(\beta)^3} \mathrm{e}^{N \phi(z)}\OO\Big(\frac{1}{N^{1/3}},\frac{N^{2\tau}}{N^{2/3}}\Big)+\OO\Big(\frac{N^{\tau}}{N^{1/3}}\Big)\right],
\end{split}\end{equation}
and the errors are uniform for $\zeta$ in our case.
Thus, integrating \eqref{integral 3.1}, we have 
\begin{equation}\label{integral 4.1}
\begin{split}
\mathcal{K}_n(z,\zeta) 
&=\mathrm{e}^{-Nz\bar{\zeta}}\Big(\frac{\mathrm{e}}{c+t}\Big)^{N(c+t)}\sqrt{\frac{N(c+t)}{2\pi}}\frac{1}{z\bar{\zeta}-c-t}(z\bar{\zeta})^{N(c+t)}\\
&\qquad \times\Bigg[\mathrm{e}^{\mathrm{i} \frac{16}{3} \xi(\beta)^3} \mathrm{e}^{N \phi(z)}\left(-\frac{\gamma_cq(\hat{s})}{2uN^{1/3}}+\OO\Big(\frac{1}{N^{1/3}},\frac{N^{2\tau}}{N^{2/3}}\Big)\right) 
+ \left(1+\OO\Big(\frac{N^{\tau}}{N^{1/3}}\Big)\right)\Bigg]+C_{N,z},
\end{split}\end{equation}
where $C_{N,z}$ is a constant of integration.
By the relation between the kernel and pre-kernel in \eqref{kernel and pre}, we have that
\begin{equation}
|{\bf K}_{n}(z,{\zeta})|=\mathrm{e}^{-\frac{N}{2}|z-\zeta|^2}|\mathcal{ K}_{n}(z,{\zeta})|.
\end{equation}
Combined with the fact that $|{\bf{K}}_n(z,\zeta)|\leq \sqrt{{\bf K}_n(z,z){\bf K}_n(\zeta,\zeta)}$, this implies that
\begin{equation}
|\mathcal{K}_n(z,\zeta)|^2\leq \mathrm{e}^{N|z-\zeta|^2}{\bf K}_n(z,z){\bf K}_n(\zeta,\zeta).
\end{equation}
For $\zeta\in S^c$, using the same estimation as \eqref{exponentially decay}, we have that, for some positive $M$,
\begin{equation}
|\mathcal{K}_n(z,\zeta)|^2\leq MN{\bf K}_n(z,z)\mathrm{e}^{N|z-\zeta|^2}\mathrm{e}^{-N\mathcal{U}_{2D}(\zeta)}.
\end{equation}
If we let $\zeta$ go to $+\infty$ along the positive real axis, by the definition of $\mathcal{U}_{2D}$ in \eqref{U2D}, one can check that $|z-\zeta|^2-\mathcal{U}_{2D}(\zeta)\rightarrow -\infty$. This yields the result that, for fixed $N$ and $z$,
\begin{equation}\label{integral 4.2}
|\mathcal{K}_n(z,\zeta)|\rightarrow 0,\qquad \zeta\rightarrow+\infty.
\end{equation}
One can also check that the first term on the right hand side of \eqref{integral 4.1} vanishes with $\zeta\rightarrow+\infty$, namely
\begin{equation}\label{integral 4.3}
|\mathcal{K}_n(z,\zeta)-C_{N,z}|\rightarrow 0,\qquad \zeta\rightarrow+\infty.
\end{equation}
Combining \eqref{integral 4.2}\eqref{integral 4.3}, and the fact that $C_{N,z}$ is irrelevant to $\zeta$, we conclude that
\begin{equation}
C_{N,z}\equiv 0.
\end{equation}
Thus, we arrive at
\begin{equation}
\begin{split}
\mathcal{K}_n(z,\zeta) 
&=\mathrm{e}^{-Nz\bar{\zeta}}\Big(\frac{\mathrm{e}}{c+t}\Big)^{N(c+t)}\sqrt{\frac{N(c+t)}{2\pi}}\frac{1}{z\bar{\zeta}-c-t}(z\bar{\zeta})^{N(c+t)}\\
&\qquad \times\Bigg[\mathrm{e}^{\mathrm{i} \frac{16}{3} \xi(\beta)^3} \mathrm{e}^{N \phi(z)}\left(-\frac{\gamma_cq(\hat{s})}{2uN^{1/3}}+\OO\Big(\frac{1}{N^{1/3}},\frac{N^{2\tau}}{N^{2/3}}\Big)\right) 
+ \left(1+\OO\Big(\frac{N^{\tau}}{N^{1/3}}\Big)\right)\Bigg].
\end{split}\end{equation}
By the relation between the kernel and the pre-kernel in \eqref{kernel and pre}, we have 
\begin{equation}\begin{split}
{\bf K}_{n}(z,{\zeta})
&=\sqrt{\frac{N(c+t)}{2\pi}}\frac{1}{z\overline{\zeta}-c-t}\frac{|z-a|^{Nc}|\zeta-a|^{Nc}}{(z-a)^{Nc}(\overline\zeta-a)^{Nc}}(z\overline{\zeta})^{(c+t)N}\Big(\frac{1}{c+t}\Big)^{N(c+t)}\\
&\qquad \times 
\mathrm{e}^{N(c+t)-\frac{N}{2}|z|^2-\frac{N}{2}|\zeta|^2}\Bigg[\left(1+\OO\Big(\frac{N^{\tau}}{N^{1/3}}\Big)\right)-\mathrm{e}^{\mathrm{i} \frac{16}{3} \xi(\beta)^3} \mathrm{e}^{N \phi(z)}\frac{\gamma_cq(\hat{s})}{2uN^{1/3}}\left(1+\OO\Big(\frac{1}{N^{\tau}},\frac{N^{\tau}}{N^{1/3}}\Big)\right) \Bigg].
\end{split}
\end{equation}
This ends the proof.
\end{proof}

\subsection{Proof of Theorem \ref{Thm_case 4}}
\label{sec: proof of case 4}
In this proof, we need a new common factor called $\widetilde{Q}$ below which facilitates our calculation. Thus, before the proof, we rewrite lamma \ref{lemma_simplification of CDI} as
\begin{equation}\label{nobody 26}
  \begin{split}
\uppercase\expandafter{\romannumeral1}_n&=-\widetilde{Q}\frac{N\alpha_n}{1+\beta_n\gamma_n} \Bigg(\Big(\frac{(c+t)(1+\beta_n\gamma_n)}{\zeta-a}-\frac{(c+t)\beta_n\gamma_n}{\zeta}\Big)\frac{p_n(\zeta)}{\mathrm{e}^{Na\zeta}\mathrm{e}^{\mathrm{i}\frac{16}{3}\xi(\beta)^3}\mathrm{e}^{tN\ell}}\\
 &\qquad +\Big(\frac{(c+t)\beta_n\alpha_n}{\zeta}+\frac{ab_n-(c+t)\beta_n\alpha_n}{\zeta-a}\Big)\frac{q_n(\zeta)}{\mathrm{e}^{Na\zeta}\mathrm{e}^{\mathrm{i}\frac{16}{3}\xi(\beta)^3}\mathrm{e}^{tN\ell}}\Bigg)^*\frac{q_n(z)}{\mathrm{e}^{\mathrm{i}\frac{8}{3}\xi(\beta)^3}\mathrm{e}^{\frac{N}{2}\left(2tg(z)+\phi(z)\right)}},\\
 \uppercase\expandafter{\romannumeral2}_n&=\widetilde{Q}\frac{1}{\overline{\zeta}}\Big(a+\frac{b_n(1+\beta_n\gamma_n)}{\alpha_n\beta_n}-b_n\frac{q_n(a)}{p_n(a)}\Big)\frac{N(Nc+n)\beta_n\gamma_n}{(Nc+n+1)(\beta_{n+1}-\beta_{n})}\\
&\qquad\times\Big(\frac{p_n(\zeta)}{\mathrm{e}^{Na\zeta}\mathrm{e}^{\mathrm{i}\frac{16}{3}\xi(\beta)^3}\mathrm{e}^{tN\ell}}-\frac{\alpha_n}{\gamma_n}\frac{q_n(\zeta)}{\mathrm{e}^{Na\zeta}\mathrm{e}^{\mathrm{i}\frac{16}{3}\xi(\beta)^3}\mathrm{e}^{tN\ell}}\Big)^*b_n\\
&\qquad\times \Big(\frac{1+\beta_n\gamma_n}{\alpha_n\beta_n}\frac{p_n(z)}{\mathrm{e}^{\mathrm{i}\frac{8}{3}\xi(\beta)^3}\mathrm{e}^{\frac{N}{2}\left(2tg(z)+\phi(z)\right)}}-\frac{q_n(z)}{\mathrm{e}^{\mathrm{i}\frac{8}{3}\xi(\beta)^3}\mathrm{e}^{\frac{N}{2}\left(2tg(z)+\phi(z)\right)}}\Big),
  \end{split}
\end{equation}
where 
\begin{equation}\label{tilde Q}
  \widetilde{Q}=  \widetilde{Q}_{z,\zeta,N}:=\mathrm{e}^{-Nz\overline{\zeta}}\frac{N^{Nc+n+1}}{\Gamma(Nc+n+1)}
  \left(\mathrm{e}^{\mathrm{i}\frac{8}{3}\xi(\beta)^3}\mathrm{e}^{\frac{N}{2}\left(2tg(z)+\phi(z)\right)}(z-a)^{Nc}\right)\left(\mathrm{e}^{Na\zeta}\mathrm{e}^{\mathrm{i}\frac{16}{3}\xi(\beta)^3}\mathrm{e}^{tN\ell}(\zeta-a)^{Nc}\right)^*.
\end{equation}
By \eqref{nobody 25}, we have
\begin{equation}\label{tilde Q asymptotics}\begin{split}
  \widetilde{Q}=&\ \mathrm{e}^{-Nz\overline{\zeta}}\Big(\frac{\mathrm{e}}{c+t}\Big)^{N(c+t)}\frac{1}{c+t}\sqrt{\frac{N(c+t)}{2\pi}}
  \left(\mathrm{e}^{\mathrm{i}\frac{8}{3}\xi(\beta)^3}\mathrm{e}^{\frac{N}{2}\left(2tg(z)+\phi(z)\right)}(z-a)^{Nc}\right)\\
  &\qquad\times  \left(\mathrm{e}^{Na\zeta}\mathrm{e}^{\mathrm{i}\frac{16}{3}\xi(\beta)^3}\mathrm{e}^{tN\ell}(\zeta-a)^{Nc}\right)^*\Big(1+\OO\big(N^{-1}\big)\Big).
\end{split}
\end{equation}
Summing up the two identities in \eqref{nobody 26}, we can write another formula similar to \eqref{somebody}, that is,
\begin{equation}\begin{split}\label{somebody 2}
  \frac{\uppercase\expandafter{\romannumeral1}_n}{\widetilde{Q}}-\frac{\uppercase\expandafter{\romannumeral2}_n}{\widetilde{Q}}&=-\mathcal{C}_1\frac{q_n(z)}{\mathrm{e}^{-\mathrm{i}\frac{8}{3}\xi(\beta)^3}\mathrm{e}^{\frac{N}{2}\left(2tg(z)+\phi(z)\right)}\mathrm{e}^{-tN\ell}}\Big(\frac{p_n(\zeta)}{\mathrm{e}^{Na\zeta}\mathrm{e}^{\mathrm{i}\frac{16}{3}\xi^3(\beta)}\mathrm{e}^{tN\ell}}\Big)^*\\
  &\qquad -\mathcal{C}_2\frac{q_n(z)}{\mathrm{e}^{-\mathrm{i}\frac{8}{3}\xi(\beta)^3}\mathrm{e}^{\frac{N}{2}\left(2tg(z)+\phi(z)\right)}\mathrm{e}^{-tN\ell}}\Big(\frac{q_n(\zeta)}{\mathrm{e}^{Na\zeta}}\Big)^*\\
  &\qquad -\mathcal{C}_3\frac{p_n(z)}{\mathrm{e}^{\mathrm{i}\frac{8}{3}\xi(\beta)^3}\mathrm{e}^{\frac{N}{2}\left(2tg(z)+\phi(z)\right)}}\Big(\frac{p_n(\zeta)}{\mathrm{e}^{Na\zeta}\mathrm{e}^{\mathrm{i}\frac{16}{3}\xi(\beta)^3}\mathrm{e}^{tN\ell}}\Big)^*\\
  &\qquad +\mathcal{C}_4\frac{p_n(z)}{\mathrm{e}^{\mathrm{i}\frac{8}{3}\xi(\beta)^3}\mathrm{e}^{\frac{N}{2}\left(2tg(z)+\phi(z)\right)}}\Big(\frac{q_n(\zeta)}{\mathrm{e}^{Na\zeta}}\Big)^*,
\end{split}
\end{equation}
where $\CC_i$'s are defined in \eqref{Def Cij}. Now we can start our proof for Theorem \ref{Thm_case 4}.
\begin{proof} 
  Note that now $z \in\Ext(\BB)\cap D_c$ while $\zeta \in \Ext(\BB)\backslash D_c$. Thus, polynomials at these two points have different asymptotics. 
  By \eqref{OP Dc} for polynomials at $z$, we have
    \begin{equation}
    \frac{q_n(z)}{\mathrm{e}^{-\mathrm{i}\frac{8}{3}\xi(\beta)^3}\mathrm{e}^{\frac{N}{2}\left(2tg(z)+\phi(z)\right)}\mathrm{e}^{-tN\ell}}
    =\frac{- \mathrm{e}^{\frac{N}{2} \phi(z)}\Psi_{11}(\xi(z);\hat{s})+\mathcal{O}\big(N^{-1/3}\big)}{\mathrm{e}^{\frac{N}{2}\phi(z)}},
  \end{equation}
  and
  \begin{equation}
    \frac{p_n(z)}{\mathrm{e}^{\mathrm{i}\frac{8}{3}\xi(\beta)^3}\mathrm{e}^{\frac{N}{2}\left(2tg(z)+\phi(z)\right)}}=\frac{ \mathrm{e}^{\frac{N}{2} \phi(z)}\Psi_{21}(\xi(z);\hat{s})+\mathcal{O}\big(N^{-1/3}\big)}{\mathrm{e}^{\frac{N}{2}\phi(z)}}.
  \end{equation}
  The boundedness of $\mathrm{e}^{N\phi(z)}$ when $z=b_c+\OO(N^{-1/3})$ has been obtained in \cite[Eq. (3.21)]{fine}. This reveals that
    \begin{equation}\begin{split}\label{qz case 4}
    &\frac{q_n(z)}{\mathrm{e}^{-\mathrm{i}\frac{8}{3}\xi(\beta)^3}\mathrm{e}^{\frac{N}{2}\left(2tg(z)+\phi(z)\right)}\mathrm{e}^{-tN\ell}}
    =\frac{- \mathrm{e}^{\frac{N}{2} \phi(z)}\Psi_{11}(\xi(z);\hat{s})+\mathcal{O}(N^{-1/3})}{\mathrm{e}^{\frac{N}{2}\phi(z)}}\\
    &= -\Psi_{11}\big(\xi(z);\hat{s}\big)+\OO\Big(\frac{1}{N^{1/3}}\Big),\end{split}
  \end{equation}
  and
  \begin{equation}\begin{split}\label{pz case 4}
    &\frac{p_n(z)}{\mathrm{e}^{\mathrm{i}\frac{8}{3}\xi(\beta)^3}\mathrm{e}^{\frac{N}{2}\left(2tg(z)+\phi(z)\right)}}
    =\frac{ \mathrm{e}^{\frac{N}{2} \phi(z)}\Psi_{21}(\xi(z);\hat{s})+\mathcal{O}(N^{-1/3})}{\mathrm{e}^{\frac{N}{2}\phi(z)}}\\
    &= \Psi_{21}\big(\xi(z);\hat{s}\big)+\OO\Big(\frac{1}{N^{1/3}} \Big).
  \end{split}
  \end{equation}
By \eqref{simple OP outside} for polynomials at $\zeta$, we have
  \begin{equation}
\frac{p_n(\zeta)}{\mathrm{e}^{Na\zeta}\mathrm{e}^{\mathrm{i}\frac{16}{3}\xi^3(\beta)}\mathrm{e}^{tN\ell}}=\mathrm{e}^{-\mathrm{i}\frac{16}{3}\xi^3(\beta)}\mathrm{e}^{-N\phi(\zeta)}P_{22}^{\zeta},\quad 
\frac{q_n(\zeta)}{\mathrm{e}^{Na\zeta}}=\mathrm{e}^{-\mathrm{i}\frac{16}{3}\xi(\beta)^3}\mathrm{e}^{-N\phi(\zeta)}P_{12}^{\zeta}.
\end{equation}
By the definition of $P_{ij}$'s in \eqref{Pij}, we have
  \begin{equation}\begin{split}\label{nobody 24}
\frac{p_n(\zeta)}{\mathrm{e}^{Na\zeta}\mathrm{e}^{\mathrm{i}\frac{16}{3}\xi^3(\beta)}\mathrm{e}^{tN\ell}}&=\mathrm{e}^{-\mathrm{i}\frac{16}{3}\xi^3(\beta)}\mathrm{e}^{-N\phi(\zeta)}\left(1+\OO\Big(\frac{1}{N^{1/3}}\Big)\right),\\
\frac{q_n(\zeta)}{\mathrm{e}^{Na\zeta}}&=\mathrm{e}^{-\mathrm{i}\frac{16}{3}\xi(\beta)^3}\mathrm{e}^{-N\phi(\zeta)}\left(\frac{q}{2r_1N^{1/3}(\zeta-b_c^*)}+\OO\Big(\frac{1}{N^{2/3}}\Big)\right).
  \end{split}
\end{equation}
Combining \eqref{qz case 4}, \eqref{pz case 4} and \eqref{nobody 24}, we have
\begin{align}
&\frac{q_n(z)}{\mathrm{e}^{-\mathrm{i}\frac{8}{3}\xi(\beta)^3}\mathrm{e}^{\frac{N}{2}\left(2tg(z)+\phi(z)\right)}\mathrm{e}^{-tN\ell}}\Big(\frac{p_n(\zeta)}{\mathrm{e}^{Na\zeta}\mathrm{e}^{\mathrm{i}\frac{16}{3}\xi^3(\beta)}\mathrm{e}^{tN\ell}}\Big)^*\\
&= -\mathrm{e}^{-\mathrm{i}\frac{16}{3}\xi(\beta)^3}\mathrm{e}^{-N\phi(\zeta)}\left(\Psi_{11}\big(\xi(z);\hat{s}\big)+\OO\Big(\frac{1}{N^{1/3}}\Big)\right)\left(1+\OO\Big(\frac{1}{N^{1/3}}\Big)\right)\\
&= -\mathrm{e}^{-\mathrm{i}\frac{16}{3}\xi(\beta)^3}\mathrm{e}^{-N\phi(\zeta)}\cdot\OO(1),
\end{align}
and
\begin{align}
&\frac{q_n(z)}{\mathrm{e}^{-\mathrm{i}\frac{8}{3}\xi(\beta)^3}\mathrm{e}^{\frac{N}{2}\left(2tg(z)+\phi(z)\right)}\mathrm{e}^{-tN\ell}}\Big(\frac{q_n(\zeta)}{\mathrm{e}^{Na\zeta}}\Big)^*\\
&= -\mathrm{e}^{-\mathrm{i}\frac{16}{3}\xi(\beta)^3}\mathrm{e}^{-N\phi(\zeta)}\left(\Psi_{11}\big(\xi(z);\hat{s}\big)+\OO\Big(\frac{1}{N^{1/3}}\Big)\right)\left(\frac{q}{2r_1N^{1/3}(\zeta-b_c^*)}+\OO\Big(\frac{1}{N^{2/3}}\Big)\right)^*,\\
&= -\mathrm{e}^{-\mathrm{i}\frac{16}{3}\xi(\beta)^3}\mathrm{e}^{-N\phi(\zeta)}\cdot\OO\big(N^{-1/3}\big),
\end{align}
and
\begin{align}
  &\frac{p_n(z)}{\mathrm{e}^{\mathrm{i}\frac{8}{3}\xi(\beta)^3}\mathrm{e}^{\frac{N}{2}\left(2tg(z)+\phi(z)\right)}} \Big(\frac{p_n(\zeta)}{\mathrm{e}^{Na\zeta}\mathrm{e}^{\mathrm{i}\frac{16}{3}\xi(\beta)^3}\mathrm{e}^{tN\ell}}\Big)^*\\
&= \mathrm{e}^{-\mathrm{i}\frac{16}{3}\xi(\beta)^3}\mathrm{e}^{-N\phi(\zeta)}\left(\Psi_{21}\big(\xi(z);\hat{s}\big)+\OO\Big(\frac{1}{N^{1/3}}\Big)\right)\left(1+\OO\Big(\frac{1}{N^{1/3}}\Big)\right)\\
&= \mathrm{e}^{-\mathrm{i}\frac{16}{3}\xi(\beta)^3}\mathrm{e}^{-N\phi(\zeta)}\Big(\Psi_{21}\big(\xi(z);\hat{s}\big)+\OO\big(N^{-1/3}\big)\Big),
\end{align}
and
\begin{align}
  &\frac{p_n(z)}{\mathrm{e}^{\mathrm{i}\frac{8}{3}\xi(\beta)^3}\mathrm{e}^{\frac{N}{2}\left(2tg(z)+\phi(z)\right)}}\Big(\frac{q_n(\zeta)}{\mathrm{e}^{Na\zeta}}\Big)^*\\
&= \mathrm{e}^{-\mathrm{i}\frac{16}{3}\xi(\beta)^3}\mathrm{e}^{-N\phi(\zeta)}\left(\Psi_{21}\big(\xi(z);\hat{s}\big)+\OO\Big(\frac{1}{N^{1/3}}\Big)\right)\left(\frac{q}{2r_1N^{1/3}(\zeta-b_c^*)}+\OO\Big(\frac{1}{N^{2/3}}\Big)\right)^*\\
&= \mathrm{e}^{-\mathrm{i}\frac{16}{3}\xi(\beta)^3}\mathrm{e}^{-N\phi(\zeta)}\cdot \OO\big(N^{-1/3}\big) .
\end{align}
Plugging the above four results and \eqref{C asymptotics} into \eqref{somebody 2}, we have
\begin{equation}\begin{split}
  \frac{\uppercase\expandafter{\romannumeral1}_n}{\widetilde{Q}}-\frac{\uppercase\expandafter{\romannumeral2}_n}{\widetilde{Q}}&=\big(\mathrm{e}^{-\mathrm{i}\frac{16}{3}\xi(\beta)^3}\mathrm{e}^{-N\phi(\zeta)}\big)^*\Bigg[\OO(N^{2/3})+\OO(N^{2/3})\\
  &\qquad -\Big(\frac{Nb_c^2}{\bar{\zeta}}+\OO\big(N^{2/3}\big)\Big)\Big(\Psi_{21}\big(\xi(z);\hat{s}\big)+\OO\big(N^{-1/3}\big)\Big) +\OO\big(N^{1/3}\big)\Bigg]\\
&=-\big(\mathrm{e}^{-\mathrm{i}\frac{16}{3}\xi(\beta)^3}\mathrm{e}^{-N\phi(\zeta)}\big)^*\left(\frac{Nb_c^2}{\bar{\zeta}}\Psi_{21}\big(\xi(z);\hat{s}\big)+\OO\big(N^{2/3}\big)\right).
\end{split}
\end{equation}
Multiplying the above identity and \eqref{tilde Q asymptotics}, we have
\begin{equation}\begin{split}
  \uppercase\expandafter{\romannumeral1}_n-\uppercase\expandafter{\romannumeral2}_n
  =&\ \widetilde{Q}\times \Big(\frac{\uppercase\expandafter{\romannumeral1}_n}{\widetilde{Q}}-\frac{\uppercase\expandafter{\romannumeral2}_n}{\widetilde{Q}}\Big)\\
  =&\ \mathrm{e}^{-Nz\overline{\zeta}}\Big(\frac{\mathrm{e}}{c+t}\Big)^{N(c+t)}\frac{1}{c+t}\sqrt{\frac{N(c+t)}{2\pi}}
  \left(\mathrm{e}^{\mathrm{i}\frac{8}{3}\xi(\beta)^3}\mathrm{e}^{\frac{N}{2}\left(2tg(z)+\phi(z)\right)}(z-a)^{Nc}\right)\\
  &\quad\times  \left(\mathrm{e}^{Na\zeta}\mathrm{e}^{\mathrm{i}\frac{16}{3}\xi(\beta)^3}\mathrm{e}^{tN\ell}(\zeta-a)^{Nc}\right)^*\Big(1+\OO\big(N^{-1}\big)\Big)\\
&\quad \times \left[-\Big(\mathrm{e}^{-\mathrm{i}\frac{16}{3}\xi(\beta)^3}\mathrm{e}^{-N\phi(\zeta)}\Big)^*\left(\frac{Nb_c^2}{\bar{\zeta}}\Psi_{21}\big(\xi(z);\hat{s}\big)+\OO\big(N^{2/3}\big)\right)\right].
\end{split}
\end{equation}
Using \eqref{nobody 27}, we can simplify the above identity as
\begin{equation}\begin{split}\label{nobody 10000}
\uppercase\expandafter{\romannumeral1}_n-\uppercase\expandafter{\romannumeral2}_n
=&-\mathrm{e}^{-Nz\overline{\zeta}}\Big(\frac{\mathrm{e}}{c+t}\Big)^{N(c+t)}\frac{N^{3/2}b_c^2}{c+t}\sqrt{\frac{c+t}{2\pi}}
  \left(\mathrm{e}^{\mathrm{i}\frac{8}{3}\xi(\beta)^3}\mathrm{e}^{\frac{N}{2}\left(2tg(z)+\phi(z)\right)}(z-a)^{Nc}\right)\\
  &\quad\times  \bar{\zeta}^{N(c+t)-1}
  \Psi_{21}\big(\xi(z);\hat{s}\big)
\left(1+\OO\big(N^{-1/3}\big)\right).
\end{split}
\end{equation}
Using the definition of $g$ in \eqref{g}, we have
\begin{equation}
  \mathrm{e}^{tNg(z)}=z^{N(c+t)}(z-a)^{-Nc}.
\end{equation}
Substituting this and \eqref{c+t and bc} into \eqref{nobody 10000}, we have
\begin{equation}\begin{split}
  \bar{\partial_{\zeta}}{\KK}_n(z,\zeta)
  &=\uppercase\expandafter{\romannumeral1}_n-\uppercase\expandafter{\romannumeral2}_n=-\mathrm{e}^{-Nz\overline{\zeta}}\Big(\frac{\mathrm{e}}{c+t}\Big)^{N(c+t)}N^{3/2}\sqrt{\frac{c+t}{2\pi}}
  \left(\mathrm{e}^{\mathrm{i}\frac{8}{3}\xi(\beta)^3}\mathrm{e}^{\frac{N}{2}\phi(z)}z^{N(c+t)}\right)\\
  &\quad\times  \bar{\zeta}^{N(c+t)-1}
  \Psi_{21}\big(\xi(z);\hat{s}\big)
\left(1+\OO\big(N^{-1/3}\big)\right).
\end{split}
\end{equation}
By integrating the above identity with respect to $\bar{\zeta}$ - following a derivation similar to that in the proof of Theorem \ref{Thm_case 3} (see Section \ref{sec:proof of case 3}), we have
\begin{equation}\begin{split}
{\KK}_n(z,\zeta)
  =&\mathrm{e}^{-Nz\overline{\zeta}}\Big(\frac{\mathrm{e}}{c+t}\Big)^{N(c+t)}\sqrt{\frac{N(c+t)}{2\pi}}\frac{1}{z\bar{\zeta}-c-t}
  \mathrm{e}^{\mathrm{i}\frac{8}{3}\xi(\beta)^3}\mathrm{e}^{\frac{N}{2}\phi(z)}(z\bar{\zeta})^{N(c+t)}\\
  &\quad\times  
  \Psi_{21}\big(\xi(z);\hat{s}\big)
\left(1+\OO\big(N^{-1/3}\big)\right).
\end{split}
\end{equation}
By the relation between pre-kernel and kernel in \eqref{kernel and pre}, we have
\begin{equation}\begin{split}
{\bf K}_{n}(z,{\zeta})=&\ \frac{\mathrm{e}^{Nz\overline\zeta}}{\mathrm{e}^{\frac{N}{2}|z|^2+\frac{N}{2}|\zeta|^2}}\frac{|z-a|^{Nc}|\zeta-a|^{Nc}}{(z-a)^{Nc}(\overline\zeta-a)^{Nc}}\\
&\times \mathrm{e}^{-Nz\overline{\zeta}}\Big(\frac{\mathrm{e}}{c+t}\Big)^{N(c+t)}\sqrt{\frac{N(c+t)}{2\pi}}\frac{1}{z\bar{\zeta}-c-t}
  \mathrm{e}^{\mathrm{i}\frac{8}{3}\xi(\beta)^3}\mathrm{e}^{\frac{N}{2}\phi(z)}(z\bar{\zeta})^{N(c+t)}\\
  &\times  
  \Psi_{21}\big(\xi(z);\hat{s}\big)
\left(1+\OO\big(N^{-1/3}\big)\right).
\end{split}\end{equation}
Simplifying the above identity, we have
\begin{equation}\begin{split}
  {\bf K}_{n}(z,{\zeta})=&\ \sqrt{\frac{N(c+t)}{2\pi}}\frac{1}{z\bar{\zeta}-c-t}\frac{|z-a|^{Nc}|\zeta-a|^{Nc}}{(z-a)^{Nc}(\overline\zeta-a)^{Nc}}(z\bar{\zeta})^{N(c+t)}
  \Big(\frac{1}{c+t}\Big)^{N(c+t)}\\
&\times  \mathrm{e}^{N(c+t)-\frac{N}{2}|z|^2-\frac{N}{2}|\zeta|^2}
  \mathrm{e}^{\mathrm{i}\frac{8}{3}\xi(\beta)^3}\mathrm{e}^{\frac{N}{2}\phi(z)} \Psi_{21}\big(\xi(z);\hat{s}\big)
\left(1+\OO\big(N^{-1/3}\big)\right).
\end{split}\end{equation}
This ends the proof.
\end{proof}
\section*{Appendix}
\phantomsection
\label{appendix}
Here, we prove that $|\mathbf{K}_n(z,\zeta)|=\OO(\sqrt{N})$ in Theorem \ref{Thm_case 3} rigorously. We consider $\zeta$ on the exterior edge and $z=b_c+u$ in $\Ext(\BB)\cap(D_c\backslash D_{\tau})$, so that
\begin{equation}\label{zeta on edge}
|\zeta|=\sqrt{c+t}, \qquad \frac 1u=\OO(N^{\tau}), \qquad 0<\tau<\frac{1}{3}.
\end{equation}
We write $A\lesssim B$, if there exists a constant $C$ so that $A\leq CB$. By Theorem (\ref{Thm_case 3}), we have
\begin{equation}
|\mathbf{K}_n(z,\zeta)|\lesssim \sqrt{N}\left|\frac{z\bar{\zeta}}{c+t}\right|^{N(c+t)}\mathrm{e}^{N(c+t)-\frac{N}{2}|z|^2-\frac{N}{2}|\zeta|^2}\left(1+M\mathrm{e}^{N\Re\phi(z)}\right),
\end{equation}
where
\begin{equation}
M:=\left|\mathrm{e}^{\mathrm{i}\frac{16}{3}\xi(\beta)^3}\frac{q(s)\gamma_c}{2uN^{1/3}}\right|=\OO(1).
\end{equation}
By \eqref{zeta on edge}, we have 
\begin{equation}\begin{split}
|\mathbf{K}_n(z,\zeta)|\lesssim \ &\sqrt{N}\exp\left\{N(c+t)\log\frac{|z|}{\sqrt{c+t}}+\frac{N}{2}(c+t)-\frac{N}{2}|z|^2\right\}\left(1+M\mathrm{e}^{N\Re\phi(z)}\right)\\
=\ & \sqrt{N}\Bigg[\exp\left\{N(c+t)\log\frac{|z|}{\sqrt{c+t}}+\frac{N}{2}(c+t)-\frac{N}{2}|z|^2\right\}\\
&\qquad +M\exp\left\{N(c+t)\log\frac{|z|}{\sqrt{c+t}}+\frac{N}{2}(c+t)-\frac{N}{2}|z|^2+N\Re\phi(z)\right\}\Bigg]\\
 :=\ &\sqrt{N}( T_1+MT_2).
\end{split}
\end{equation}
Therefore, we only need to prove that both $T_1$ and $T_2$ are bounded. For $T_1$, by the inequality $\log x\leq x-1$, we have 
\begin{equation}
T_1\leq \exp\left\{N\sqrt{c+t}|z|-\frac{N}{2}(c+t)-\frac{N}{2}|z|^2\right\}=\exp\left\{-\frac{N}{2}\left(|z|-\sqrt{c+t}\right)^2\right\}\leq 1.
\end{equation}
For $T_2$, using \eqref{phi}, we have
\begin{equation}
T_2=\exp\left\{N\left(\frac{c+t}{2}\log\frac{|z|^2}{c+t}+\frac{c+t}{2}-\frac{|z|^2}{2}+a\Re(z)+c\log|z-a|+\Re(t\ell)\right)\right\}.
\end{equation}
Using the fact that $a\Re(z)-\frac{|z|^2}{2}=\frac{a^2-|z-a|^2}{2}$, we have 
\begin{equation}\begin{split}
T_2&=\exp\left\{N\left(\frac{c+t}{2}\log\frac{|z|^2}{c+t}+\frac{c+t}{2}+\frac{a^2-|z-a|^2}{2}+c\log|z-a|+\Re(t\ell)\right)\right\}\\
&=\exp \left\{\frac{Nc}{2}\left[\log\frac{|z-a|^2}{c}+1-\frac{|z-a|^2}{c}\right]+N\left(\frac{c}{2}\log c-\frac{c+t}{2}\log(c+t)+\frac{t}{2}+\frac{a^2}2+\Re(t\ell)\right)\right\}.
\end{split}
\end{equation}
Similarly, using $\log x\leq x-1$, the term inside the square bracket is non-positive, so we only need to check the rest terms. We define
\begin{equation}
h(t):=\frac{c}{2}\log c-\frac{c+t}{2}\log(c+t)+\frac{t}{2}+\frac{a^2}2+\Re(t\ell).
\end{equation}
By \eqref{l} and \eqref{b and beta}, we have
\begin{equation}
h(t_c)=0, \qquad h^\prime(t)=\log\frac{|\beta|}{\sqrt{c+t}}.
\end{equation}
For $t=t_c+\OO(N^{-2/3})$, one can check that $|\beta|=\sqrt{c+t} $ for $t\leq t_c$, while $|\beta|<\sqrt{c+t} $ for $t> t_c$. By this, we have
\begin{equation}
h(t)\leq h(t_c)=0,\qquad t=t_c+\OO(N^{-2/3}).
\end{equation}
This indicates that the exponent of $T_2$ is non-positive, and thus $T_2$ is also bounded. 

\section*{Acknowledgments}
The authors thank Yacin Ameur for suggesting this research topic and Joakim Cronvall for his interest in this work and for helpful discussions. The authors further confirm that no artificial intelligence was used in the mathematical content of this paper.

\bibliographystyle{abbrv} 
\bibliography{references}
\end{document}